\documentclass[sigconf,nonacm]{acmart}

\AtBeginDocument{%
  }

\copyrightyear{2027}
\acmYear{2027}
\setcopyright{cc}
\setcctype{by}
\acmConference[KDD '27]{Proceedings of the 33rd ACM SIGKDD Conference on Knowledge Discovery and Data Mining V.1}{August 01--05, 2027}{San Jose, CA, USA}
\acmBooktitle{Proceedings of the 33rd ACM SIGKDD Conference on Knowledge Discovery and Data Mining V.1 (KDD '27), August 01--05, 2027, San Jose, CA, USA}
\acmDOI{10.1145/3862868.3871268}
\acmISBN{979-8-4007-3134-1/2027/08}

\usepackage{amsmath}
\usepackage{mathtools}
\usepackage{tikz}
\usepackage{mathdots}
\usepackage{amsfonts}
\usepackage{amsthm}
\usepackage{latexsym}
\usepackage{graphicx}
\usepackage{color}
\usepackage{hyperref}
\usepackage[linesnumbered,ruled,vlined]{algorithm2e}
\usepackage{booktabs}
\usepackage{arydshln}
\usepackage{bm}
\usepackage{multirow}
\usepackage{makecell}
\usepackage{booktabs}
\usepackage{balance}
\usepackage{subcaption}

\RequirePackage[edges]{forest}
\usetikzlibrary{arrows.meta}
\usetikzlibrary{tikzmark}
\usetikzlibrary{bending}
\RequirePackage{multicol}
\usetikzlibrary{shadows}
\RequirePackage{tikz-qtree}
\usetikzlibrary{shadows.blur}

\DeclareMathOperator*{\argmin}{arg\,min}

\usepackage{xcolor}

\theoremstyle{plain}
\newtheorem{theorem}{Theorem}[section]

\theoremstyle{definition}

\theoremstyle{remark}

\theoremstyle{plain}
\newtheorem{problem}[theorem]{Problem}

\usepackage[many]{tcolorbox}
\usepackage{xcolor}

\begin{document}

\title[Minimizing Polarization and Disagreement in AI-Mediated Communication]{Minimizing Polarization and Disagreement\\ in AI-Mediated Communication}

\author{Atsushi Miyauchi}
\orcid{0000-0002-6033-6433}
\affiliation{%
  \institution{Intesa Sanpaolo}
  \city{Turin}
  \country{Italy}
}
\email{atsushi.miyauchi@intesasanpaolo.com}

\begin{abstract}
Communication on social media is increasingly mediated by AI systems that help users compose and revise messages. Such mediation can alter users' expressed opinions, potentially amplifying polarization and disagreement. We initiate the study of algorithmic interventions to mitigate these effects. We introduce an AI-mediated Friedkin--Johnsen opinion-dynamics model with stance-preserving extremizing mediation, in which AI systems transform opinions before they are perceived by others while preserving their stances and amplifying their magnitudes. Based on this model, we formulate the AI-mediation deactivation problem: deactivate AI mediation for a limited number of users to minimize the polarization--disagreement index at equilibrium. We establish strong inapproximability for this problem, motivating practical heuristics. Although a naive greedy algorithm is a natural benchmark, it requires recomputing an equilibrium for every remaining node at each iteration, which is computationally prohibitive on large networks. To address this issue, we derive an approximate improvement score that exploits the structure of the equilibrium dynamics to estimate the objective decrease caused by deactivating each node. The scores of all nodes can be computed collectively using a single sparse adjoint linear solve. This yields the Approximate-Improvement-Screened Greedy algorithm (AIS-Greedy), which screens candidates using the score and performs exact equilibrium evaluations only within the screened set. Experiments on real-world social networks show that AIS-Greedy nearly matches naive greedy in solution quality while substantially reducing running time.
\end{abstract}

\ccsdesc[500]{Theory of computation~Mathematical optimization}
\ccsdesc[500]{Human-centered computing~Social network analysis}

\keywords{Social media platforms, social networks, opinion dynamics, polarization, combinatorial optimization, computational social science}

\maketitle

\newcommand\kddavailabilityurl{https://doi.org/10.5281/zenodo.24390984}

\ifdefempty{\kddavailabilityurl}{}{
\begingroup\small\noindent\raggedright\textbf{KDD Availability Link:}\\
The source code of this paper has been made publicly available at \url{\kddavailabilityurl}.
\endgroup
}

\section{Introduction}\label{sec:intro}

Social media platforms such as X, Bluesky, and LinkedIn serve as critical infrastructures for public communication.
Their widespread adoption has enabled interactions that transcend geographical boundaries and has accelerated the formation of public opinion, sometimes serving as a powerful force for collective action, civic engagement, and political accountability~\cite{Gainous+13,Van+13}.
At the same time, these platforms also pose significant risks, including the widespread dissemination of misinformation, intensified user conflict, and polarization that deepens societal divisions and undermines democratic deliberation~\cite{Bail22}.

To address these risks, a large body of work has studied algorithmic interventions in opinion dynamics~\cite{Hartman+22,Interian+21,Li+21,Miyauchi+26}.
In this line of work, users' interactions and opinion formation processes are modeled using opinion-dynamics models such as the DeGroot model~\cite{DeGroot74} and the Friedkin--Johnsen (FJ) model~\cite{Friedkin+99}.
These models mathematically describe how opinions evolve and possibly converge to an equilibrium over a social network, thereby forming the basis for algorithmic interventions that aim to mitigate harmful collective outcomes such as user conflict and polarization.
Such outcomes are often quantified through the polarization--disagreement index~\cite{Musco+18}, where polarization captures the extremity of users' opinions~\cite{Matakos+17} and disagreement captures opinion differences across edges of the social network~\cite{Bindel+15}.

However, existing studies on algorithmic interventions in opinion dynamics, whether for mitigating polarization and disagreement or for optimizing other objectives, have focused almost exclusively on human-to-human communication.
This assumption is increasingly restrictive.
On contemporary social media platforms, content is no longer purely human-generated; rather, users often compose, revise, and refine messages with the assistance of AI systems~\cite{Hancock+20}.
For example, users may rely on AI-assisted writing tools embedded in social media platforms, such as LinkedIn's ``Strengthen post'' function, to rewrite user-generated content so that it becomes more polished, engaging, or persuasive.
In doing so, these tools can make expressed opinions appear more salient, confident, and rhetorically forceful, rather than merely improving their fluency or readability.
Such changes in expression may affect how strongly opinions are perceived by others, and can therefore have substantial implications for user conflict and polarization.
This makes it increasingly important to incorporate the effect of AI mediation when studying algorithmic interventions in opinion dynamics on contemporary social media platforms.

Very recently, \citet{Tsirtsis+26} initiated the study of AI-mediated communication in social media platforms and analyzed its effects both theoretically and empirically.
They first show that LLMs from several popular model families introduce biases when instructed to edit human-written texts on contested social and political topics.
Building on this observation, they introduce a generalization of the FJ model in which AI systems sit between users on a social network and transform the opinions that users express and perceive.
They theoretically characterize the equilibrium of this model (with a certain AI-mediation model) and empirically show that biases introduced by AI systems in human communication can be amplified through the network, thereby shifting collective opinion in their direction.
Despite this demonstrated impact of AI-mediated transformations on opinion formation, algorithmic interventions for mitigating harmful collective outcomes in AI-mediated communication remain largely unexplored.

\subsection{Our Contributions}\label{sec:intro_contribution}
In this paper, we initiate the study of algorithmic interventions for mitigating polarization and disagreement in AI-mediated communication.
Building on a novel intervention problem on AI-mediated opinion dynamics, 
we develop an optimization framework for designing interventions that better reflect how opinions are formed, transformed, and perceived on contemporary social media platforms.
This perspective can lead to more realistic and effective strategies for mitigating user conflict and polarization.

To this end, we first revisit the AI-mediated FJ model introduced by \citet{Tsirtsis+26}.
In their framework, users' opinions evolve according to the standard FJ dynamics, while each opinion shared with other users is transformed by an AI-mediated transformation.
This framework is general enough to incorporate a variety of AI-mediated transformations. 
Their empirical analysis reveals rich, topic-dependent transformations under actual LLM-assisted rewriting.
Across 4 LLM families, 13 contested topics, and 2 assisted-writing tasks, they show that LLM-generated rewrites can systematically alter expressed opinions even when instructed to preserve the voice and meaning of the original text.
In a subsequent analysis, they restrict attention to generated texts whose predicted stance matches that of the original text, motivated by the observation that users would be unlikely to share rewrites that contradict their intended stance.
For gemma-3-12b-it, they then estimate topic-specific mappings between original and rewritten opinions.
Some of these mappings, including those for cloning, death penalty, and school uniforms, exhibit outward shifts on both sides of the stance boundary, qualitatively resembling stance-preserving extremization.

Motivated by this pattern, we study a simple symmetric abstraction in which AI mediation preserves a user's stance while amplifying the magnitude of the expressed opinion.
Specifically, for a given user's opinion $x\in[-1,1]$ on a topic, where $0$ indicates neutrality and larger (resp. smaller) values indicate more positive (resp. more negative) opinions, the transformation maps $x$ to $\alpha x$ capped at the boundaries of the interval $[-1,1]$, where $\alpha \in [1,\infty)$ controls the strength of extremization.
We show that the resulting AI-mediated FJ model admits an equilibrium and provide a sufficient condition under which the equilibrium is unique and every trajectory converges to it.
This guarantees the well-definedness of the objective function considered below.

Based on this opinion-dynamics model, we formulate the AI-mediation deactivation problem, 
in which a platform deactivates the extremizing AI-mediated transformation for a limited number of users to minimize the polarization--disagreement index at equilibrium. 
We show that the objective function is neither nonincreasing nor supermodular, implying that the standard greedy algorithm does not immediately yield a nontrivial approximation.
Moreover, we prove that the problem is strongly NP-hard and that, for any constant $\delta\in(0,1)$, it admits no polynomial-time $|E|^{1-\delta}$-approximation algorithm unless $\mathrm{P}=\mathrm{NP}$, where $E$ denotes the edge set. 

Given this strong inapproximability, we develop a practical heuristic algorithm. 
We first consider a naive greedy algorithm that iteratively adds the node yielding the smallest objective value and returns the best subset encountered during the process.
Since each candidate evaluation requires computing an equilibrium, this algorithm has quadratic time complexity even for a constant budget, 
making it computationally prohibitive on large networks.
To address this issue, we derive an approximate improvement score that estimates the objective decrease caused by deactivating a node, by exploiting the structure of the equilibrium dynamics. 
Crucially, the scores of all nodes can be computed collectively using a single sparse adjoint linear solve. 
This yields the Approximate-Improvement-Screened Greedy algorithm (AIS-Greedy), 
which in each iteration computes the scores of all nodes, selects the $k$ remaining nodes with the highest scores, and evaluates the exact objective value only for these $k$ candidates. 
For constant $k$ and budget, AIS-Greedy runs in linear time, making it suitable for large-scale networks. 

We conduct extensive experiments on real-world social networks under a variety of parameter settings. 
We first show that the stance-preserving extremizing AI-mediated transformations can largely increase the polarization--disagreement index at equilibrium, 
highlighting the need for the algorithmic interventions. 
We then compare AIS-Greedy with the naive greedy algorithm and several baseline methods.
The results demonstrate that AIS-Greedy outperforms the other methods; 
in particular, it achieves orders-of-magnitude speedups over the naive greedy algorithm while largely preserving its solution quality. 
Additional experiments validate the approximate improvement score and the naive greedy benchmark and demonstrate robustness across alternative parameter and opinion settings.
Perhaps surprisingly, we also find that deactivating AI mediation at only a small fraction of the nodes can yield a lower polarization--disagreement index than completely disabling AI mediation throughout the network. This finding suggests that carefully targeted management of AI mediation may outperform its complete removal, offering a more nuanced and potentially encouraging perspective on AI-mediated communication.

\section{Related Work}\label{sec:related}
Algorithmic interventions in opinion dynamics have extensively been studied. 
The goals of this line of work range from shaping aggregate public opinion for applications such as marketing to mitigating harmful collective outcomes such as user conflict and polarization.
Accordingly, the objectives studied in the literature include overall opinion~\cite{Gionis+13}, which quantifies the sum or average of users' opinions, polarization and disagreement~\cite{Bindel+15,Matakos+17,Musco+18}, and other measures.
Among these objectives, the minimization of the polarization--disagreement index, initiated by \citet{Musco+18}, is particularly relevant to our work.
Subsequent studies have considered interventions on innate opinions~\cite{Zhu+22}, network structure~\cite{Zhu+21,Yi+20}, social feeds~\cite{Cinus+23}, timeline algorithms~\cite{Zhou+24_2}, and recommender systems~\cite{Kuhne+25}, as well as settings with limited or unknown information~\cite{Chen+18,Chaitanya+24,Cinus+25,Cinus+25_2}.
A complementary line of work studies adversarial interventions that maximize polarization and disagreement~\cite{Gaitonde+20,Chen+22_2,Tu+23,Zareer+25}.
\citet{Bhalla+25} studied how link recommendations interact with opinion dynamics and can amplify polarization and disagreement. 
We refer the reader to existing surveys for broader discussions~\cite{Hartman+22,Interian+21,Li+21,Miyauchi+26}. 

Lim and Bentley~\cite{Lim+22} introduced the Social Opinion Amplification Model (SOAM), 
an extension of the Hegselmann--Krause bounded-confidence model~\cite{Hegselmann+02} in which some users express amplified versions of their actual opinions, 
motivated by attention-seeking behavior on social media, and showed that such amplification can induce extreme polarization. 
They also examined two predefined countermeasures: removing users after repeated amplification and repeatedly disseminating balanced opinions. 
While SOAM attributes amplification to user behavior rather than AI mediation, SOAM and our model both deal with the amplification of expressed opinion. 
Our work differs in both the opinion dynamics and the intervention strategy: 
we build on the FJ model and use a node-specific multiplicative transformation for AI-mediated expression, 
whereas SOAM uses bounded-confidence dynamics with stochastic additive amplification; 
moreover, we solve a budgeted optimization problem for selectively deactivating mediation rather than simply applying predefined countermeasures.

Our opinion-dynamics model is also related to existing models that distinguish continuous underlying opinions from coarse or discrete representations. \citet{Martins08} distinguishes continuous opinions from discrete actions, \citet{Xing+26} study the FJ dynamics with continuous opinions observed through binary outputs, and \citet{Gao+25} consider dynamics in which nodes observe only their neighbors' opinion orientations. 
Our model approaches a similar sign-only communication regime when the strength of extremization becomes arbitrarily large, although our focus is on finite amplification motivated by AI mediation.

Several algorithmic techniques used in prior work are related to ours. 
Gradient-based methods have been developed for continuous interventions under the FJ model, 
including optimization of susceptibility parameters \cite{Marumo+21} and recommender-system design \cite{Kuhne+25}. 
For discrete interventions, \citet{Matakos+17} exploited linear-algebraic structure to accelerate greedy opinion moderation, 
while \citet{Zhu+22} approximated marginal gains over candidate nodes to obtain a scalable greedy algorithm. 
Our problem differs in that evaluating each candidate requires computing nonlinear dynamics. 
AIS-Greedy addresses this bottleneck by approximating candidate-specific equilibrium changes through a shared linear surrogate based on the underlying FJ dynamics, 
computing the resulting scores for all candidates with a single adjoint solve, and evaluating only shortlisted candidates under the original dynamics.

Our work is also related to influence maximization~\cite{Kempe+15}, as both problems select a subset of nodes to affect a dynamical process on a network. However, influence maximization typically seeks to maximize diffusion spread, whereas our problem minimizes the polarization--disagreement index at the equilibrium of nonlinear opinion dynamics.

The growing adoption of AI systems and LLMs on social media platforms has prompted increasing research attention~\cite{Moller+26,Thapa+25}.
Prior work has examined their effects on online content and user behavior, including misinformation generation~\cite{Shah+24} and changes in user engagement~\cite{Coppolillo+25}, as well as their broader implications for human learning and knowledge production~\cite{Peterson+25,Wachter+24}. Other
studies have investigated the implications of AI-mediated communication
and advanced AI systems for political representation and democratic processes~\cite{Kreps+23,Summerfield+25}. The work most closely related to
ours is that of \citet{Tsirtsis+26}, who initiated the study of collective
opinion formation when generative AI mediates human-to-human communication on social networks. Whereas their primary focus is on characterizing how
AI-mediated transformations affect collective opinion, 
we study algorithmic interventions that selectively
manage AI mediation to mitigate harmful collective outcomes, specifically polarization and disagreement.

\section{Opinion-Dynamics Models}\label{sec:model}

In this section, we present the AI-mediated FJ model with a stance-preserving extremizing mediation, 
an opinion-dynamics model that serves as the basis for our optimization problem, and then analyze its fundamental properties.

\subsection{Friedkin--Johnsen Model}

We first review the standard FJ model. 
Let $G=(V,E,w)$ be a directed graph with positive edge weights, 
where an edge $(i,j)\in E$ indicates that $i$ pays attention to $j$ (e.g., $i$ follows $j$ on X) and is therefore influenced by $j$. 
An undirected graph can be handled naturally by regarding each undirected edge $\{i,j\}$ as two directed edges $(i,j)$ and $(j,i)$. 
The weight function $w\colon E\to \mathbb{R}_{>0}$ quantifies the strength of this relationship (e.g., the extent of exposure in the feed).
Let $W=(w_{ij})_{i,j\in V}$ denote the weighted adjacency matrix of $G$, where $w_{ij}=w((i,j))$ if $(i,j)\in E$ and $w_{ij}=0$ otherwise.
Define the (row-)random-walk matrix $P$ by $P_{ij}=\frac{w_{ij}}{\sum_{k\in V} w_{ik}}$ for $i,j\in V$.
For a node $i$ with zero out-degree, we set $P_{ii}=1$ and $P_{ij}=0$ for all $j\neq i$. 
By construction, $P$ is row-stochastic, i.e., $\sum_{j\in V} P_{ij}=1$ for every $i\in V$.
Each node possesses an innate opinion, which remains fixed over time, and an expressed opinion, 
which is updated by combining its innate opinion with its neighbors' expressed opinions, depending on its susceptibility to persuasion. 
An innate-opinion vector is denoted by $\bm{s}\in [-1,1]^V$, where $s_i$ represents an innate opinion of node $i\in V$, 
and a susceptibility vector is denoted by $\bm{\lambda}\in [0,1)^V$, 
where $\lambda_i$ quantifies susceptibility to persuasion of node $i$: the higher the value of $\lambda_i$ is, the more susceptible the node $i$ is. 

The FJ dynamics evolve in discrete time. 
The (expressed-)opinion vector $\bm{z}^{(t)}\in \mathbb{R}^V$ at time $t=1,2,\dots$ is determined based on $\bm{z}^{(t-1)}$ as follows: 
\begin{equation*}
 \bm{z}^{(t)}=(I-\Lambda)\bm{s}+\Lambda P\bm{z}^{(t-1)},\quad 
 \bm{z}^{(0)}=\bm{s}, 
\end{equation*}
where $\Lambda=\mathrm{Diag}(\bm{\lambda})$ is the diagonal matrix where $\Lambda_{ii}=\lambda_i$ for $i\in V$.  
It is well known that the limit of the opinion vector is given by 
\begin{equation*}
  \bm{z}^{(\infty)}
  \coloneqq \lim_{t\rightarrow \infty} \bm{z}^{(t)} = (I - \Lambda P)^{-1} (I-\Lambda) \bm{s}, 
\end{equation*}
which exists since $\Lambda_{ii}=\lambda_i < 1$ for every $i\in V$.

\subsection{AI-Mediated Friedkin--Johnsen Model}

In the AI-mediated FJ model introduced by \citet{Tsirtsis+26}, 
each node updates its expressed opinion by combining its innate opinion with the \emph{perceived} expressed opinions of its neighbors, depending on its susceptibility to persuasion.
Specifically, the (expressed-)opinion vector $\bm{z}^{(t)}\in \mathbb{R}^V$ at time $t=1,2,\dots$ is determined based on $\bm{z}^{(t-1)}$ as follows: 
\begin{equation*}
 \bm{z}^{(t)}=(I-\Lambda)\bm{s}+\Lambda P\bm{f}(\bm{z}^{(t-1)}),\quad 
 \bm{z}^{(0)}=\bm{s}, 
\end{equation*}
where $\bm{f}(\bm{z}^{(t-1)})=(f(z^{(t-1)}_i))_{i\in V}$ and $f\colon [-1,1]\rightarrow [-1,1]$ represents an AI-mediated transformation, such as one induced by an AI-assisted writing tool. 
The theoretical analysis of \citet{Tsirtsis+26} focuses on a specific affine transformation that pulls users' expressed opinions toward the AI's neutral point.

Motivated by the empirical patterns discussed in Section~\ref{sec:intro_contribution}, 
we introduce a \emph{stance-preserving extremizing mediation}, 
which preserves the sign of
each opinion while amplifying its magnitude.
Let $\bm{\alpha}\in [1,\infty)^V$ be an extremizing-parameter vector, 
where $\alpha_i$ represents how much the mediator for $i\in V$ amplifies the opinion's intensity. 
Specifically, for $i\in V$, the AI mediator $f_{\alpha_i}\colon [-1,1]\rightarrow [-1,1]$ is defined as: 
\begin{equation*}
f_{\alpha_i}(x)=
\begin{cases}
-1,  & x\in [-1,-\frac{1}{\alpha_i}), \\
\alpha_i x,  & x\in [-\frac{1}{\alpha_i}, \frac{1}{\alpha_i}),\\
1,  & x\in [\frac{1}{\alpha_i}, 1].
\end{cases}
\end{equation*}
This AI mediator preserves the sign of the user’s opinion, and hence does not flip the user’s stance, 
but amplifies the opinion’s intensity by pushing it away from the neutral point 0, 
where the amplification degree depends on the extremizing parameter $\alpha_i$. 
This transformation is intended to model the behavior of AI-assisted writing tools that make expressed opinions more salient, confident, or rhetorically forceful without changing their stance.
Based on this, we consider the following AI-mediated FJ dynamics: 
\begin{equation*}
 \bm{z}^{(t)}=(I-\Lambda)\bm{s}+\Lambda P\bm{f}_{\bm{\alpha}}(\bm{z}^{(t-1)}),\quad 
 \bm{z}^{(0)}=\bm{s}, 
\end{equation*}
where $\bm{f}_{\bm{\alpha}}(\bm{z}^{(t-1)})=(f_{\alpha_i}(z^{(t-1)}_i))_{i\in V}$. 

Here we analyze fundamental properties of this opinion-dynamics model. The following theorem guarantees the existence of an equilibrium. Due to space limitations, the proofs of all theorems are deferred to the Appendix.
\begin{theorem}\label{thm:equilibrium}
For any $\bm{\alpha} \in [1,\infty)^V$, the AI-mediated FJ dynamics under the mediation $\bm{f}_{\bm{\alpha}}$ admits an equilibrium $\bm z^*\in [-1,1]^V$ satisfying 
$\bm{z}^*=(I-\Lambda)\bm{s}+\Lambda P\bm{f}_{\bm{\alpha}}(\bm{z}^*)$. 
\end{theorem}

The next theorem specifies a sufficient condition under which the equilibrium is unique and every trajectory converges to it: 
\begin{theorem}\label{thm:uniqueness}
Let $\Gamma=\mathrm{Diag}(\bm{\alpha})$ be the diagonal matrix where $\Gamma_{ii}=\alpha_i$ for $i\in V$.  
Let $\rho(\Lambda P\Gamma)$ be the spectral radius of the matrix $\Lambda P\Gamma$. 
If $\rho(\Lambda P\Gamma)<1$, then the equilibrium $\bm{z}^*$ of the AI-mediated FJ model under the mediation $\bm{f}_{\bm{\alpha}}$ is unique,
and every trajectory converges to it. 
\end{theorem}
This result is key to ensuring that the objective function of our optimization problem is well defined.

\section{Problem Formulation and Characteristics}\label{sec:problem}

In this section, we formulate our optimization problem for mitigating polarization and disagreement in the AI-mediated FJ model, and then discuss its characteristics. 
To this end, we first revisit the polarization--disagreement index, which combines the extremity of opinions and opinion differences across edges of the social network.
Let $\bm{z}\in[-1,1]^V$ be an opinion vector. We employ the polarization index $\pi(\bm{z})=\|\bm{z}\|_2^2$ of \citet{Matakos+17},
which measures the squared extremity of opinions from the neutral point $0$. 
Note that $0$ is not an arbitrary coordinate origin or a value chosen adaptively by the platform 
but the semantically defined neutral point of the issue-specific stance scale, as in \citet{Matakos+17}. 
This interpretation is particularly natural in our setting because the AI-mediated transformation itself amplifies opinions away from this neutral point.

To relate this measure to mean-centered polarization used by \citet{Musco+18}, 
let us take the mean $\overline{z}=\sum_{v\in V}z_v/|V|$. Then
\begin{equation}\label{eq:polarization-decomposition}
    \pi(\bm{z})
    =\|\bm{z}-\overline{z}\bm{1}\|_2^2+|V|\overline{z}^2.
\end{equation}
The first term is the mean-centered, variance-based polarization measure used by \citet{Musco+18}, whereas the second captures the displacement of the population mean from the neutral stance. Thus, unlike a purely mean-centered measure, our polarization index also captures collective displacement from neutrality; for example, a unanimous extreme profile $\bm{z}=\bm{1}$ or $\bm{z}=-\bm{1}$ has high polarization despite having zero dispersion.

The disagreement index $\eta(\bm{z})$ is defined as 
\begin{equation*}
\eta(\bm{z})=\sum_{\{i,j\}: (i,j)\in E\lor (j,i)\in E}\overline{w}_{ij}(z_i-z_j)^2, 
\end{equation*}
where
\begin{equation*}
\overline{w}_{ij}=\frac{w_{ij}+w_{ji}}{\bm{1}[(i,j)\in E]+\bm{1}[(j,i)\in E]}. 
\end{equation*}
This index is the weighted sum of the squared opinion differences over all
unordered node pairs that are connected by at least one directed edge,
naturally generalizing the disagreement index for undirected
graphs~\cite{Bindel+15}.
Based on these two quantities, the polarization-disagreement index is defined as 
$\mathrm{PD}(\bm{z})=\pi(\bm{z})+\eta(\bm{z})$.

\subsection{Problem Formulation}
We are now ready to formulate our intervention problem, 
in which a platform deactivates the extremizing AI-mediated transformation for a limited number of users to minimize the polarization--disagreement index at equilibrium: 
\begin{problem}[Polarization and Disagreement Minimization via AI-Mediation Deactivation]\label{prob:deactivation}
We are given an edge-weighted directed graph $G=(V,E,w)$, an innate-opinion vector $\bm{s}\in [-1,1]^V$, 
a susceptibility vector $\bm{\lambda}\in [0,1)^V$, 
an extremizing-parameter vector $\bm{\alpha}\in [1,\infty)^V$, and a budget $b\in \mathbb{Z}_{>0}$, 
where $\rho(\Lambda P\Gamma)<1$ holds. 
The goal is to find a target set $T\subseteq V$ with $|T|\leq b$ 
that minimizes the polarization-disagreement index at equilibrium of the AI-mediated FJ model under the mediation $\bm{f}_{\bm{\alpha}}$ 
after deactivating AI mediation at every node in $T$. 
Mathematically, find $T\subseteq V$ with $|T|\leq b$ that minimizes
\begin{equation*}
\mathrm{PD}(\bm{z}^*(T))=\pi(\bm{z}^*(T))+\eta(\bm{z}^*(T)), 
\end{equation*}
where $\bm{z}^*(T)\in [-1,1]^V$ is the equilibrium satisfying
\begin{equation*}
\bm z^*(T)
= (I-\Lambda)\bm{s}+\Lambda P\bm f_{\bm{\alpha}(T)}(\bm z^*(T)),
\end{equation*}
where $\bm{\alpha}(T)\in [1,\infty)^V$ is such that 
\begin{equation*}
\alpha(T)_i
=
\begin{cases}
1, & i\in T,\\
\alpha_i, & i\in V\setminus T.
\end{cases}
\end{equation*}
Note that $\rho(\Lambda P\Gamma)<1$ ensures $\rho(\Lambda P \mathrm{Diag}(\bm{\alpha}(T)))<1$ for any $T\subseteq V$, 
which guarantees that the equilibrium $\bm{z}^*(T)$ is unique and the objective function is well-defined (cf.~Theorem~\ref{thm:uniqueness}). 
\end{problem}

Deactivating the extremizing mediation need not mean denying a user access to AI assistance altogether. For example, in an AI-assisted writing setting, a platform could route selected users to a non-amplifying version of the assistant while retaining grammatical or stylistic support. If such an alternative were costless and preferable for every user, universal replacement would be the natural intervention. However, changing the default mediation may affect functionality that some users value; hence, we study a budgeted selective intervention. The binary intervention also has a direct operational interpretation as switching between two mediation configurations, whereas continuous attenuation would require calibration to controllable system behavior.

\subsection{Characteristics}\label{subsec:problem-characteristics}
A notable mathematical feature of the problem is that deactivating mediation at more nodes does not necessarily reduce the objective. The reason is that influence in the FJ model is assimilative: amplifying the expressed opinion of an opposite-side neighbor can move a user toward neutrality. For example, consider a bidirectional two-node network on $V=\{1,2\}$ with unit edge weights, $\bm{s}=(1/2,-1/2)^\top$, $\bm{\lambda}=(1/5,1/5)^\top$, and $\bm{\alpha}=(2,2)^\top$. Here, $\rho(\Lambda P\Gamma)=2/5<1$, so the equilibrium is unique for every target set. If mediation is deactivated only at node 2, the equilibrium is $\bm{z}^*(\{2\})=(8/23,-6/23)^\top$ with $\mathrm{PD}(\bm{z}^*(\{2\}))=296/529$. If mediation is additionally deactivated at node 1, so that the target set becomes $V$, the equilibrium is $\bm{z}^*(V)=(1/3,-1/3)^\top$ with $\mathrm{PD}(\bm{z}^*(V))=2/3>296/529$. Thus, enlarging the target set from $\{2\}$ to $V$ increases the objective, showing that the objective is not necessarily nonincreasing.

The following theorem records the above fact and further shows that the objective function is not supermodular, 
implying that the standard greedy algorithm does not immediately yield a nontrivial approximation guarantee.
\begin{theorem}\label{thm:nonmonotone}
The objective function of Problem~\ref{prob:deactivation} is neither nonincreasing nor supermodular. 
\end{theorem}

We further establish the computational complexity and strong inapproximability of the problem: 
\begin{theorem}\label{thm:inapprox}
Problem~\ref{prob:deactivation} is strongly NP-hard. 
Moreover, for any constant $\delta \in(0,1)$, 
Problem~\ref{prob:deactivation} admits no polynomial-time $|E|^{1-\delta}$-approximation algorithm, unless $\mathrm{P}=\mathrm{NP}$. 
\end{theorem}
The proof is based on a polynomial-time reduction from Exact Cover by $3$-Sets (X3C), 
which is known to be NP-hard~\cite{Garey+02}. 
Given this strong inapproximability, we turn to the development of practical heuristic algorithms.

\section{Algorithm}\label{sec:algorithm_deactivation}

In this section, we design AIS-Greedy, a scalable heuristic algorithm for the AI-mediation deactivation problem.

\subsection{Naive Greedy}

We first present a naive greedy algorithm. 
Although the objective is neither nonincreasing nor supermodular, making standard greedy approximation guarantees inapplicable, the algorithm remains a natural heuristic. 
It repeatedly adds the node yielding the best one-step extension while retaining the best prefix encountered, since adding a node need not improve the objective. 
The entire procedure is described in Algorithm~\ref{alg:naive-greedy}. 
Note that the sequential selections are computational steps of an offline optimization procedure rather than interventions during opinion evolution.

\begin{algorithm}[t]
\caption{Naive greedy}\label{alg:naive-greedy}
\SetKwInput{Input}{Input}
\SetKwInput{Output}{Output}
\Input{$G=(V,E,w)$, $\bm{s}\in [-1,1]^V$, $\bm{\lambda}\in [0,1)^V$, $\bm{\alpha}\in [1,\infty)^V$, and $b\in \mathbb{Z}_{>0}$}
$T^{(0)}\leftarrow \emptyset$ and $T_\mathrm{best}\leftarrow T^{(0)}$\;
\For{$i = 0,1,\dots, b-1$}{
  $v^{(i)}\in \argmin_{v\in V\setminus T^{(i)}} \mathrm{PD}(\bm{z}^*(T^{(i)}\cup \{v\}))$\;
  $T^{(i+1)}\leftarrow T^{(i)}\cup \{v^{(i)}\}$\;
  \textbf{if} $\mathrm{PD}(\bm{z}^*(T^{(i+1)}))<\mathrm{PD}(\bm{z}^*(T_\mathrm{best}))$ \textbf{then} $T_\mathrm{best}\leftarrow T^{(i+1)}$\;
}
\Return{$T_\mathrm{best}$}.
\end{algorithm}

We analyze the time complexity of this algorithm. 
Let $\tau_\mathrm{eq}$ denote the time required to compute an equilibrium $\bm{z}^*(T)$ for a given $T\subseteq V$ to the desired accuracy. 
In each round, the naive greedy algorithm evaluates all remaining nodes, and hence its overall running time is $O(b|V|\tau_\mathrm{eq})$. 
If the equilibrium is computed by fixed-point iteration~\cite{Berinde07}, each iteration only requires applying the mediation function and performing sparse matrix computations.
Therefore, $\tau_\mathrm{eq}=O(R_\mathrm{eq}(|V|+|E|))$, where $R_\mathrm{eq}$ is the number of fixed-point iterations. 
Thus, even if $R_\mathrm{eq}$ is treated as a constant, the overall running time becomes $O(b|V|(|V|+|E|))$, 
suggesting that the naive greedy algorithm is computationally prohibitive for large networks.

\subsection{AIS-Greedy}
\label{sec:fga-greedy}

To overcome the scalability issue of the naive greedy algorithm, 
we develop the Approximate-Improvement-Screened Greedy algorithm (AIS-Greedy). 
The naive greedy algorithm evaluates the exact objective value for every
remaining node in each iteration.
Although this yields the best one-node extension of the current solution,
the resulting $O(|V|)$ equilibrium computations per iteration make the
algorithm prohibitively expensive on large networks.
To reduce this computational cost, we derive the approximate improvement score, 
which approximates the marginal improvement obtained by deactivating each remaining node.
Crucially, the scores of all nodes can be computed simultaneously using a single sparse adjoint linear solve.
AIS-Greedy screens candidate nodes using the score and evaluates the exact objective value only for the screened candidates. 

\smallskip
\noindent
\textbf{Approximate Improvement Score.}
We first derive the approximate improvement score. Fix an incumbent target set
$T\subseteq V$ and let $\bm z^*=\bm z^*(T)$ for simplicity. For each
$v\in V$, define its \emph{deactivation gap} by
\begin{equation}\label{eq:deactivation_gap}
    \Delta_v(T)
    =
    z_v^*
    -
    f_{\alpha(T)_v}(z_v^*).
\end{equation}
At the current equilibrium $\bm z^*$, deactivating AI mediation at node
$v$ changes its mediated opinion from
$f_{\alpha(T)_v}(z_v^*)$ to $z_v^*$. Thus, when evaluated at the same
equilibrium, the mediated-opinion vector changes exactly by
$\bm f_{\bm\alpha(T\cup\{v\})}(\bm z^*)
    -
    \bm f_{\bm\alpha(T)}(\bm z^*)
    =
    \Delta_v(T)\mathbf e_v$,
where $\mathbf e_v\in\mathbb R^V$ denotes the standard basis vector
corresponding to $v$.

We next approximate how this local change propagates through the network.
To evaluate the effect of deactivating node $v$, the quantity of ultimate
interest is the exact equilibrium change $\bm z^*(T\cup\{v\})-\bm z^*(T)$.
Computing this quantity directly, however, requires solving the
post-intervention nonlinear fixed-point problem separately for every
candidate $v$, which leads to the same per-candidate equilibrium
computations as in the naive greedy algorithm. More generally, any 
propagation approximation based on a candidate-dependent post-intervention
operator that requires a separate linear (or nonlinear) solve for each candidate would retain the main computational bottleneck.
To obtain a scalable approximation with a propagation operator shared across all
candidates, we hold the local perturbation $\Delta_v(T)\mathbf e_v$ fixed at the current equilibrium and propagate subsequent
opinion changes through the underlying FJ dynamics without further AI-mediated transformation.

Let $\bm d_v^{(r)}$ denote the surrogate expressed-opinion change after $r$ propagation steps. 
Then we have 
\begin{equation*}
\bm d_v^{(r+1)}=\Lambda P\left(\bm d_v^{(r)}+\Delta_v(T)\mathbf e_v\right),\quad 
\bm d_v^{(0)} = \bm 0. 
\end{equation*}
Although the underlying FJ update is affine, perturbations propagate
linearly through $\Lambda P$, because the innate-opinion term cancels when taking
differences. By induction,
\begin{equation*}
    \bm d_v^{(r)}
    =
    \Delta_v(T)
    \sum_{\ell=1}^{r}(\Lambda P)^\ell\mathbf e_v.
\end{equation*}
Since $P$ is row-stochastic and $\lambda_i<1$ for every $i\in V$, $\rho(\Lambda P)\leq \|\Lambda P\|_\infty =\max_{i\in V}\lambda_i<1$. 
Therefore, the sequence converges, and we define the
\emph{approximate equilibrium change} by
\begin{equation*}
    \widehat{\Delta\bm z}_v(T)
    =
    \lim_{r\to\infty}\bm d_v^{(r)}
    =
    \Delta_v(T)
    (I-\Lambda P)^{-1}\Lambda P\mathbf e_v. 
\end{equation*}
This vector is the exact equilibrium response of the linear propagation
surrogate to the fixed local perturbation, but only an approximation to
the equilibrium change under the original nonlinear AI-mediated dynamics.

To estimate the resulting objective change, we use the negative first-order directional change as the
\emph{approximate improvement score}:
\begin{align*}
    \operatorname{score}(v;T)
    &=
    -\nabla_{\bm z}\mathrm{PD}(\bm z^*)^\top\widehat{\Delta\bm z}_v(T)\\
    &=
    -\Delta_v(T)
    \nabla_{\bm z}\mathrm{PD}(\bm z^*)^\top
    (I-\Lambda P)^{-1}\Lambda P\mathbf e_v.
\end{align*}
A large positive score predicts a large decrease in the objective, whereas a
negative score predicts an increase. 

The scores of all remaining nodes can be computed simultaneously using a
single sparse adjoint linear solve. Let $\bm u(T)\in\mathbb R^V$ satisfy
    $(I-\Lambda P)^\top\bm u(T)
    =
    \nabla_{\bm z}\mathrm{PD}(\bm z^*)$.
Then
\begin{equation}\label{eq:ai_score}
    \operatorname{score}(v;T)
    =
    -\Delta_v(T)\bm u(T)^\top\Lambda P\mathbf e_v
    =
    -\Delta_v(T)
    \left((\Lambda P)^\top\bm u(T)\right)_v.
\end{equation}
Thus, after solving the adjoint system, the scores of all remaining nodes
can be obtained using one sparse matrix--vector multiplication and
elementwise operations.

\smallskip
\noindent
\textbf{Algorithm.}
At each iteration, AIS-Greedy computes the approximate improvement scores of all remaining nodes, forms a shortlist of the top-$k$ candidates, 
and evaluates the exact objective value only for these candidates. 
The entire procedure is described in Algorithm~\ref{alg:ais-greedy}. 
The screening parameter $k$ controls the trade-off between computational cost and solution quality.
When $k=1$, the candidate set contains only a node with the largest score, 
and the algorithm repeatedly selects according to the score.
When $k=|V|$, the algorithm evaluates every possible one-node extension and coincides with the naive greedy algorithm.
Intermediate values of $k$ allow exact equilibrium computations to be restricted to a small set of candidates that are predicted to yield large improvements.

\begin{algorithm}[t]
\caption{AIS-Greedy}\label{alg:ais-greedy}
\SetKwInput{Input}{Input}
\SetKwInput{Output}{Output}
\Input{$G=(V,E,w)$, $\bm{s}\in [-1,1]^V$, $\bm{\lambda}\in [0,1)^V$, $\bm{\alpha}\in [1,\infty)^V$, $b\in \mathbb{Z}_{>0}$, and $k\in \mathbb{Z}_{>0}$}
$T^{(0)}\leftarrow \emptyset$ and $T_\mathrm{best}\leftarrow T^{(0)}$\;
\For{$i=0,1,\dots, b-1$}{
Compute $\bm u(T^{(i)})\in\mathbb{R}^V$ that satisfies 
$\left(I-\Lambda P \right)^\top\bm u(T^{(i)})
= \nabla_{\bm z}\mathrm{PD}(\bm z^*(T^{(i)}))$\;
Compute $\textbf{score}^{(i)}=(\text{score}(v;T^{(i)}))_{v\in V}$ based on \eqref{eq:ai_score}\;
  $\text{Cand}^{(i)}\leftarrow \{v\in V\setminus T^{(i)}: \text{$v$ has one of the $k$ largest scores over $V\setminus T^{(i)}$}\}$\;
  $v^{(i)}\in \argmin_{v\in \text{Cand}^{(i)}} \mathrm{PD}(\bm{z}^*(T^{(i)}\cup \{v\}))$\;
  $T^{(i+1)}\leftarrow T^{(i)}\cup \{v^{(i)}\}$\;
  \textbf{if} $\mathrm{PD}(\bm{z}^*(T^{(i+1)}))<\mathrm{PD}(\bm{z}^*(T_\mathrm{best}))$ \textbf{then} $T_\mathrm{best}\leftarrow T^{(i+1)}$\;
}
\Return{$T_\mathrm{best}$}.
\end{algorithm}

\smallskip
\noindent
\textbf{Time Complexity.}
We analyze the time complexity of AIS-Greedy. 
Let $\tau_{\mathrm{adj}}$ denote the time required to solve the adjoint system at the current target set $T^{(i)}$. 
Each iteration of AIS-Greedy first solves the adjoint system and computes the approximate improvement scores $\textbf{score}^{(i)}$. 
It then selects the (at most) $k$ most promising remaining nodes according to the scores, 
and finally evaluates the exact objective value only for those $k$ candidate nodes. 
The $k$ largest entries of $\textbf{score}^{(i)}$ can be obtained using a linear-time selection algorithm such as median of medians. 
Therefore, the running time of the overall algorithm is $O(b(\tau_\mathrm{adj}+|V|+ k\tau_\mathrm{eq}))$. 
To solve the adjoint system, we construct $\left(I-\Lambda P \right)^\top$ and $\nabla_{\bm z}\mathrm{PD}(\bm z^*(T^{(i)}))$, 
and compute the solution $\bm u(T^{(i)})\in\mathbb{R}^V$. 
We can do this using an iterative sparse linear solver, such as GMRES~\cite{Saad+86} or Bi-CGSTAB~\cite{vanderVorst92}. 
Therefore, we can evaluate $\tau_\mathrm{adj}=O(R_\mathrm{lin}(|V|+|E|))$, where $R_\mathrm{lin}$ is the number of iterations used by the sparse linear solver. 
Thus, if $k$ and $R_\mathrm{lin}$ are treated as constants (in addition to $R_\mathrm{eq}$), 
the overall running time becomes $O(b(|V|+|E|))$, 
suggesting that the algorithm is applicable to large-scale networks.

\section{Experiments}\label{sec:experiment}

We conduct experiments on real-world social networks across a range of parameter settings. 
We first investigate how the stance-preserving extremizing AI-mediated transformation affects the polarization--disagreement index at equilibrium. 
We then evaluate our proposed algorithm, AIS-Greedy, against several baseline methods in terms of solution quality and running time.

\subsection{Experimental Setup}

\noindent
\textbf{Instances.}
Table~\ref{tab:instances} lists the social networks used in our main experiments, 
all of which are obtained from Network Repository~\cite{Rossi+15}. 
For unweighted networks, we assign unit weight to every edge. 
For undirected networks, we replace each edge $\{u,v\}$ with two directed edges, $(u,v)$ and $(v,u)$, having the same weight. 
If a network is not weakly connected, we retain only its largest weakly-connected component. 
Accordingly, the numbers of nodes and edges reported in Table~\ref{tab:instances} correspond to this component. 
For each network, we specify the instance parameters as follows:
\begin{itemize}
\leftskip=-15pt
\item Innate-opinion vector $\bm{s}\in[-1,1]^V$: We test two options.
The first is the uniform setting, where each innate opinion is sampled independently as $s_v\sim\mathrm{Uniform}(-1,1)$.
The second is the polarized setting, where each node is assigned a positive or negative sign with equal probability, 
and then its absolute value is sampled from a truncated normal distribution on $[0,1]$ with mean $0.5$ and standard deviation $0.15$.
\item Extremizing-parameter vector $\bm{\alpha}\in[1,\infty)^V$: We test two options.
The first is the homogeneous setting: $\alpha_v=2$ for all $v\in V$.
The second is the heterogeneous setting: each extremizing parameter is sampled independently as $\alpha_v\sim\mathrm{Uniform}(1,3)$.
These parameter settings are stylized and are not empirically calibrated; rather, they are chosen to conduct controlled experiments under homogeneous and heterogeneous extremization regimes.
\item Susceptibility-parameter vector $\bm{\lambda}\in[0,1)^V$: For simplicity, we use only the homogeneous setting, where all nodes have the same susceptibility value.
To ensure that the objective functions are well defined, each instance is required to satisfy $\rho(\Lambda P\Gamma)<1$.
After generating $\bm{\alpha}$ as above, we set $\lambda_v=\min\left\{\frac{1-\epsilon}{\rho(P\Gamma)},\,0.5\right\}$ for all $v\in V$ with $\epsilon=0.01$, 
where $\rho(P\Gamma)$ is computed approximately using power iteration. 
The cap at $0.5$ is used to keep susceptibility at a moderate level so that innate opinions retain certain weight. 
\end{itemize}
As a result, for each network, we obtain four parameter settings, corresponding to the combinations of the two types of innate-opinion vectors $\bm{s}$ and the two types of extremizing-parameter vectors $\bm{\alpha}$. 
For each parameter setting, we vary the budget $b=1,2,\dots, 500$.  

\begin{table}[t]
\caption{Social networks used in the experiments.}\label{tab:instances}
\centering
\begin{tabular}{lrrr}
\toprule
Name & $|V|$ & $|E|$ \\
\midrule
soc-wiki-Vote & 889 & 2,914 \\
soc-hamster & 2,000 & 32,194 \\
soc-advogato & 5,054 & 49,821 \\
soc-epinions & 26,588 & 100,120 \\
soc-Slashdot0902 & 82,168 & 948,464 \\
soc-youtube & 495,957 & 3,873,496 \\
\bottomrule
\end{tabular}
\end{table}

\smallskip
\noindent
\textbf{Algorithms.}
We compare our proposed algorithm, AIS-Greedy, with the following baseline methods:
\begin{itemize}
\leftskip=-15pt
\item USampling-Greedy:
This method uses the same screened-greedy framework as AIS-Greedy, but constructs
$\mathrm{Cand}^{(i)}$ by sampling $k$ nodes uniformly at random without replacement
from $V \setminus T^{(i)}$ (or by selecting all remaining nodes if fewer than $k$
nodes remain). We repeat this method five times with different random seeds and
report the mean and standard deviation of both the objective value and running
time.
\item NeighborPD-Greedy:
This method also uses the screened-greedy framework, but
constructs $\mathrm{Cand}^{(i)}$ using an alternative score. Let
$\bm{z}^* = \bm{z}^*(T^{(i)})$. 
We define the \emph{current PD share} of node $u$ as
$\text{share}_u^{(i)} = (z^*_u)^2 + \frac{1}{2}\sum_{w\in V}\overline{w}_{uw}(z^*_u - z^*_w)^2$, 
where $\overline{w}_{uw}=0$ if neither $(u,w)$ nor $(w,u)$ belongs to $E$. 
Each disagreement term is divided equally between its two endpoints so that $\sum_{u\in V} \text{share}_u^{(i)} = \mathrm{PD}(\bm{z}^*)$.
For each $v \in V$, its \emph{NeighborPD score} is defined as
\begin{equation*}
\text{NeighborPD}^{(i)}(v)
= |\Delta_v(T^{(i)})| \sum_{u\in V} \left(\lambda_u P_{uv}\cdot \text{share}_u^{(i)}\right), 
\end{equation*}
where $\Delta_v(T^{(i)})$ is the deactivation gap defined in \eqref{eq:deactivation_gap}. 
The first factor measures the change in the mediated opinion of $v$ caused by deactivation, 
whereas the second factor aggregates the current PD shares of the nodes
directly influenced by $v$, weighted by their influence strengths.
We construct $\mathrm{Cand}^{(i)}$ by selecting the top-$k$ remaining nodes
according to this score, or all remaining nodes if fewer than $k$ nodes remain.
\item Greedy: This is the naive greedy algorithm given in Algorithm~\ref{alg:naive-greedy},
which evaluates every remaining node at each iteration.
\end{itemize}
For AIS-Greedy, USampling-Greedy, and NeighborPD-Greedy, we use screening parameters $k=1,10,100$ to examine the trade-off between computational cost and solution quality. 
Since all evaluated algorithms proceed iteratively with respect to the budget $b$, we run each algorithm once with the maximum budget $b=500$ 
and report the solution quality and running time at intermediate budget values. 
We set a time limit of 1,800 seconds for all algorithms. 

\smallskip
\noindent
\textbf{Code and Environment.}
All algorithms were implemented in Python, with performance-critical numerical kernels implemented in C++ and compiled using the \texttt{-O3} optimization flag. The implementation was developed with assistance from OpenAI's Codex. All experiments were conducted on an Apple Mac mini equipped with an Apple M1 chip and 16~GB of RAM.

\subsection{Effect of the AI-Mediated Transformations}
\begin{figure}
\includegraphics[width=0.22\textwidth]{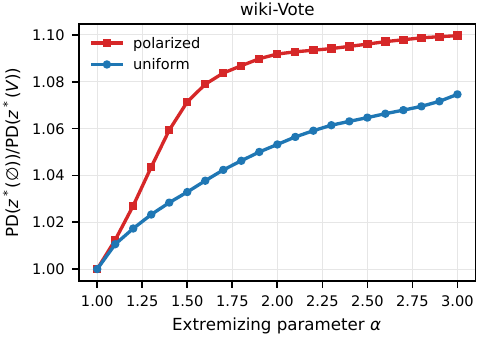}
\includegraphics[width=0.22\textwidth]{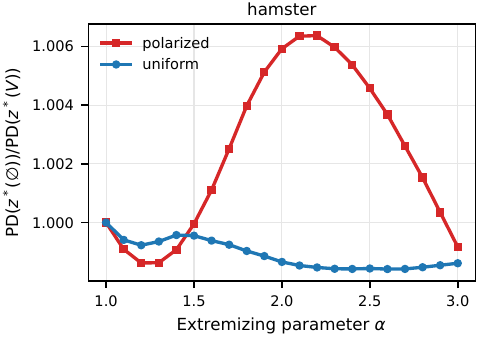}
\includegraphics[width=0.22\textwidth]{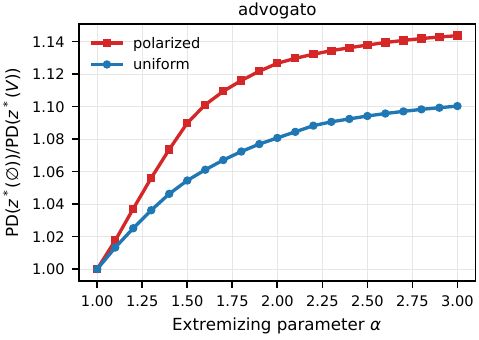}
\includegraphics[width=0.22\textwidth]{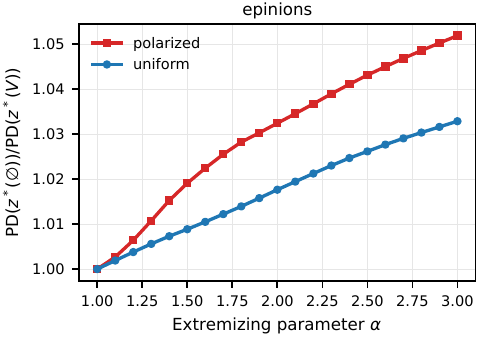}
\includegraphics[width=0.22\textwidth]{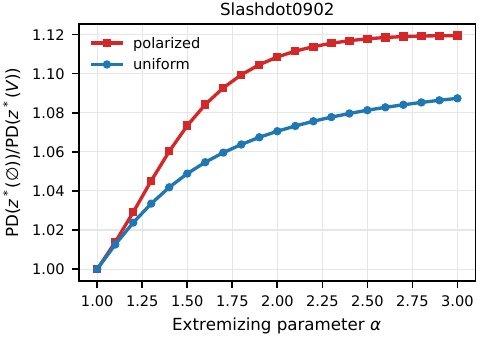}
\includegraphics[width=0.22\textwidth]{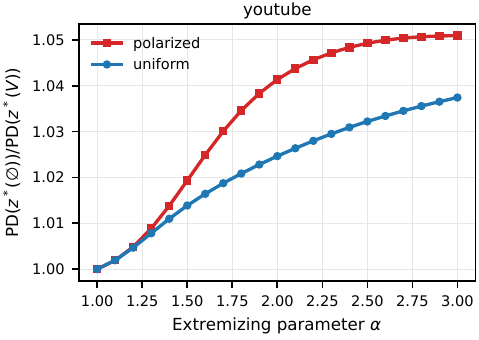}
\caption{
Effect of stance-preserving extremizing transformations on the equilibrium polarization--disagreement index.}\label{fig:transformation-effect}
\end{figure}

Figure~\ref{fig:transformation-effect} illustrates the effect of the stance-preserving extremizing AI-mediated transformation on the polarization--disagreement index. 
For each network and innate-opinion setting, we use a homogeneous extremizing-parameter vector $\bm{\alpha}$, 
in which every node has the same parameter value $\alpha_v=\alpha$. 
We vary this common value over $\alpha=1.0,1.1,\dots,3.0$. 
We compute a single homogeneous $\bm{\lambda}$ for $\alpha_\text{max}=3.0$ as described above, and use this same $\bm{\lambda}$ throughout $\alpha=1.0,1.1,\dots,3.0$. 
This guarantees that the sufficient condition for equilibrium uniqueness and convergence remains satisfied for every $\alpha\leq\alpha_\text{max}$. 
Here, all parameters other than $\alpha$ remain fixed; therefore, the observed trend across different values of $\alpha$ is attributable solely to the extremizing parameter.
In the figure, we compute the ratio of the polarization--disagreement index at equilibrium with AI mediation to that without AI mediation, i.e., 
$\frac{\mathrm{PD}(\bm{z}^*(\emptyset))}{\mathrm{PD}(\bm{z}^*(V))}$. 

As can be seen, the polarization--disagreement index generally increases with the extremizing parameter, with the exception of hamster. The rate of increase becomes moderate around $\alpha\in [1.5,2.0]$, after which the amplification gradually saturates, especially for the polarized innate-opinion vectors. These results demonstrate that the AI-mediated transformation can amplify polarization and disagreement, thereby motivating the interventions on AI mediation studied in this paper.

The polarization index decomposes into a mean-centered dispersion term and a population-mean term, as in \eqref{eq:polarization-decomposition}. We therefore examine which term drives the change in polarization under the transformation considered in Figure~\ref{fig:transformation-effect}. Across the six networks, both innate-opinion settings, and all 20 values of $\alpha\in \{1.1,\dots,3.0\}$, polarization increased in every case, while the absolute change in the mean equilibrium opinion from $\alpha=1$ was at most $0.0281$. Moreover, the change in the mean term accounted for at most $2.51\%$ of the polarization increase; hence, at least $97.49\%$ was attributable to increased dispersion. Thus, the increase in polarization under our stance-preserving transformation is overwhelmingly dispersion-driven rather than caused by a collective directional shift.

\begin{figure*}[h!]
\includegraphics[width=0.236\textwidth]{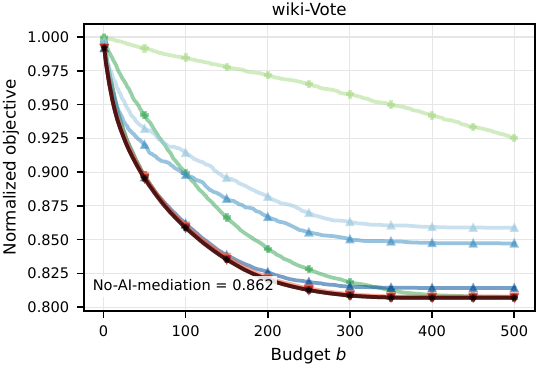}
\includegraphics[width=0.236\textwidth]{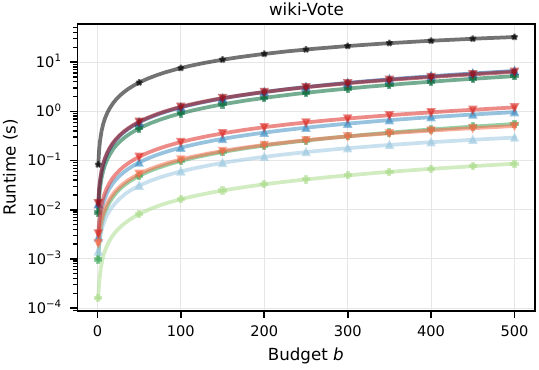}
\includegraphics[width=0.236\textwidth]{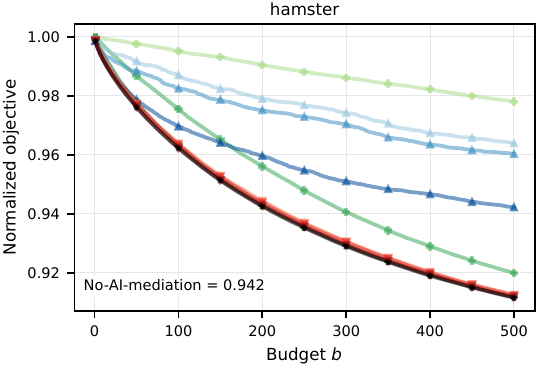}
\includegraphics[width=0.236\textwidth]{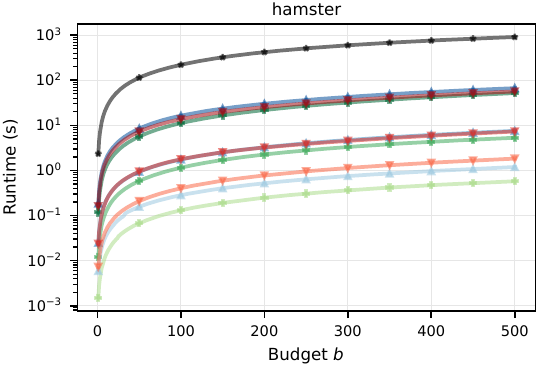}
\includegraphics[width=0.236\textwidth]{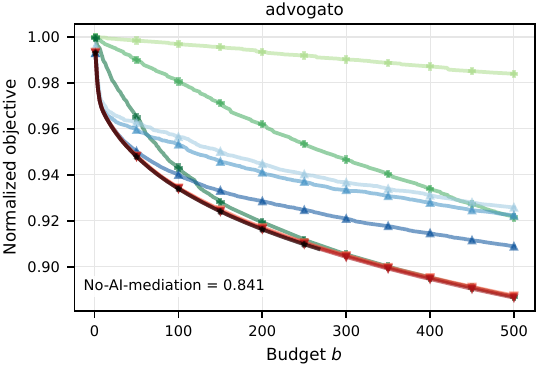}
\includegraphics[width=0.236\textwidth]{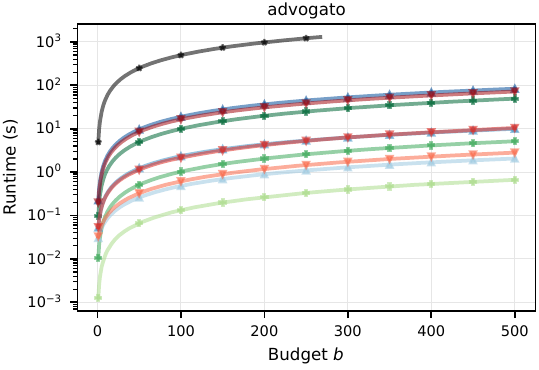}
\includegraphics[width=0.236\textwidth]{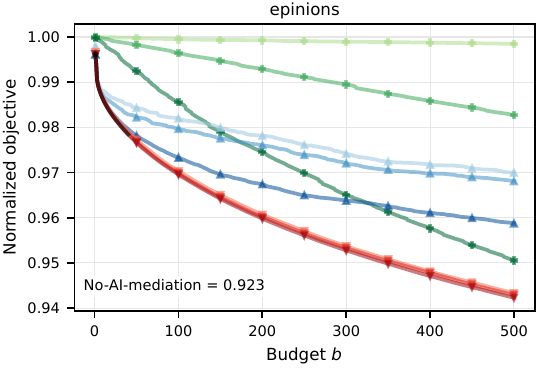}
\includegraphics[width=0.236\textwidth]{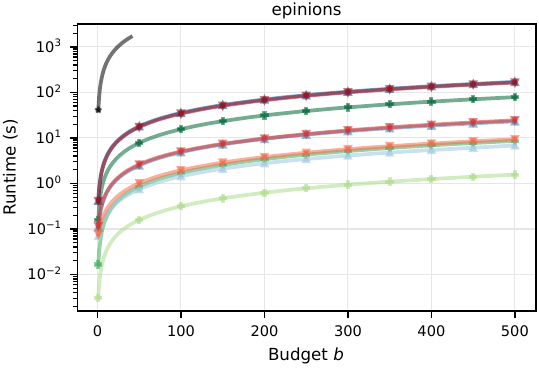}
\includegraphics[width=0.236\textwidth]{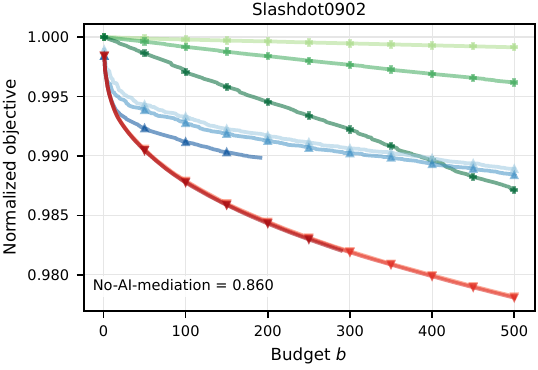}
\includegraphics[width=0.236\textwidth]{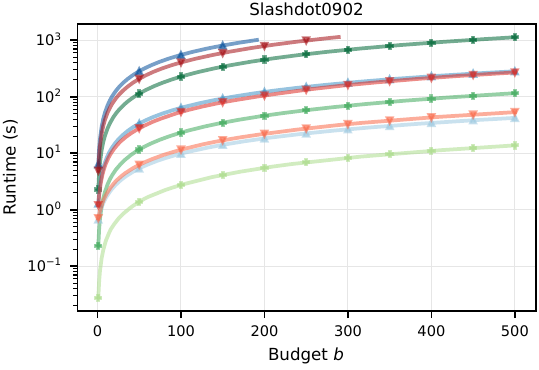}
\includegraphics[width=0.236\textwidth]{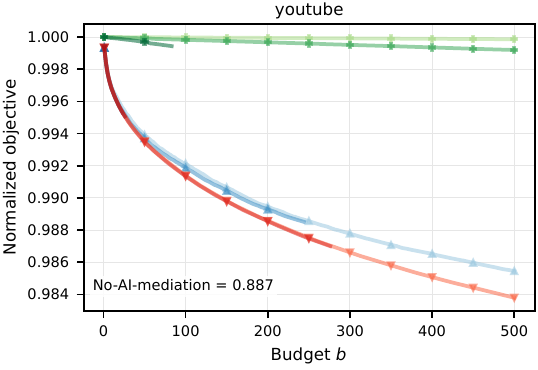}
\includegraphics[width=0.236\textwidth]{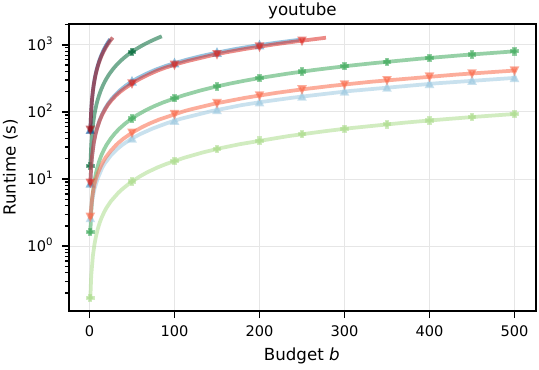}
\par\vspace{1mm}
\includegraphics[width=0.98\textwidth]{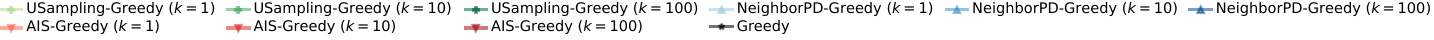}
\caption{Performance comparison of the algorithms. Left: Normalized objectives. Right: Corresponding running times.}
\label{fig:performance-deactivation}
\end{figure*}

\subsection{Performance of Algorithms}

Figure~\ref{fig:performance-deactivation} presents the performance of the algorithms averaged over the four parameter settings. 
As a measure of the solution quality, we use the normalized objective, which is defined to be the objective value of the output divided by that of the empty set (i.e., the polarization--disagreement index at equilibrium with all AI mediations activated), so that how much percentage of the polarization--disagreement index is decreased is easily seen. 

\smallskip
\noindent
\textbf{Overall Performance.}
As shown in the figure, Greedy achieves the best solution quality, but is
applicable only to small networks. In fact, it did not complete within the
1,800-second time limit even on advogato
($|V|=\text{5,054}$ and $|E|=\text{49,821}$) for budget $b=270$.
In contrast, our proposed AIS-Greedy algorithm is substantially more
scalable. With screening parameters $k\in\{1,10\}$, it completed on all
networks for the maximum budget $b=500$, with the exception of the largest network, youtube. 
Despite this improvement in scalability, AIS-Greedy achieves solution quality quite close to that of Greedy.
Increasing the screening parameter $k$ generally improves the objective
value, but the differences are small. Even with $k=1$, AIS-Greedy nearly
matches Greedy.

The baseline algorithms, USampling-Greedy and NeighborPD-Greedy, exhibit
scalability comparable to that of AIS-Greedy, but achieve substantially
worse solution quality. USampling-Greedy with $k\in \{10,100\}$ performs relatively well for
large budgets, but poorly for small budgets. NeighborPD-Greedy generally
outperforms USampling-Greedy for small budgets, but often converges to a
worse final objective value. Since all three algorithms use the same
screened-greedy framework, these results empirically demonstrate the
effectiveness of our approximate improvement score.

AIS-Greedy generally used nearly all the available budget. 
Excluding timed-out runs, on all networks other than wiki-Vote, it used the full budget for $k=10,100$ and in $99.6\%$ of runs for $k=1$. 
On wiki-Vote, the mean selected-set sizes at $b=500$ were $371.5$, $363.0$, $364.75$ for $k=1,10,100$, respectively.

\smallskip
\noindent
\textbf{Quality of the Approximate Improvement Score.}
To better understand why AIS-Greedy achieves objective values close to those of Greedy, 
we directly examine how well its approximate improvement score ranks the true marginal improvements.
We conduct this diagnostic on wiki-Vote and hamster, where exact candidate-wise evaluation is feasible for every $b\leq 500$. 
For each of the four parameter settings and $k\in\{1,10,100\}$, we ran AIS-Greedy up to $b=500$ 
and additionally computed the exact marginal improvement of every remaining node at each iteration. 

For $k=1,10,100$, respectively, the mean Spearman correlations between the approximate scores and exact improvements were 
$0.95,0.91,0.90$ on wiki-Vote and $0.95,0.95,0.95$ on hamster, indicating strong overall ranking agreement. 
The corresponding Hit@$k$ rates, i.e., the fractions of iterations in which the exact best candidate was included in the screened set, 
were $16.7\%,20.8\%,82.7\%$ and $3.4\%,3.7\%,15.0\%$, showing that exact-best recovery is network-dependent. 
However, when Hit@$100$ failed and the exact-best improvement was positive, that improvement relative to the current objective was 
only $0.0015\%$ on average ($0.0023\%$ at maximum) on wiki-Vote and $0.024\%$ on average ($0.072\%$ at maximum) on hamster. 
Thus, the score reliably preserves the broad candidate ordering, while its occasional failure to include the exact best candidate had little practical effect in these experiments.

\smallskip
\noindent
\textbf{Quality of the Greedy Baseline.}
Since Greedy has no optimality guarantee, we assess the empirical loss associated with its heuristic nature. On the small networks soc-karate ($b\leq 8$) and soc-dolphins ($b\leq 6$)~\cite{Rossi+15}, where exhaustive search is feasible, Greedy was exactly optimal in 52 of the 56 instances across the four parameter settings; its mean relative objective excess over the optimum was $0.025\%$, and the worst was $0.774\%$. We also tested a local-search variant of Greedy that allows additions, deletions, and one-for-one replacements. Across the same four settings, we ran it independently for each of $b=10,20,30$ on karate, $b=10,20,\dots,60$ on dolphins, and $b=100,200,\dots,500$ on wiki-Vote. 
It did not underperform Greedy and improved $4/12$, $14/24$, and $1/20$ instances, respectively, with a maximum relative increase in objective reduction of $3.12\%$. This flexibility came at substantial computational cost: aggregated over the tested instances, its running time was $10.0$, $17.3$, and $206.3$ times that of Greedy on karate, dolphins, and wiki-Vote, respectively. 

\smallskip
\noindent
\textbf{Robustness of the Results.}
To examine whether the relative performance of AIS-Greedy is robust to both synthetic parameter draws and dependence between innate opinions and network structure, 
we conduct two additional experiments on wiki-Vote, hamster, advogato, and epinions, 
for which AIS-Greedy with $k=100$ completes all four parameter settings up to $b=500$.
First, we repeat the original experiment using five independent draws of the innate-opinion vector and, in the heterogeneous setting, the extremization parameters. 
Across the four networks, AIS-Greedy achieves $97.14$--$99.04\%$, $98.27$--$99.85\%$, and $99.59$--$99.99\%$ 
of the objective reduction achieved by Greedy for $k=1,10,100$, respectively. 
The standard deviation of this percentage across the five independent draws was at most $1.17$ percentage points.
Thus, the near-Greedy performance observed in Figure~\ref{fig:performance-deactivation} is robust to the particular synthetic draws. 
Second, we consider innate opinions correlated with network structure. 
For each opinion setting, we preserve the sampled (multi)set of innate opinions 
but assign them to nodes in the order induced by the Fiedler vector~\cite{Fiedler73} of the symmetrized graph Laplacian. 
The corresponding ratios to Greedy are $77.16$--$98.92\%$, $92.68$--$99.85\%$, and $99.46$--$100.00\%$ for $k=1,10,100$, respectively. 
Thus, smaller candidate sets can be more sensitive to network-correlated opinions, whereas \(k=100\) remains consistently close to Greedy.

\smallskip
\noindent
\textbf{Comparison with Complete Deactivation.}
The annotation ``No-AI-mediation'' in Figure~\ref{fig:performance-deactivation} 
indicates the normalized polarization--disagreement index when AI mediation is deactivated for every node. 
Perhaps surprisingly, on wiki-Vote and
hamster, the algorithms achieve lower normalized objective values by
deactivating AI mediation for only a small fraction of the nodes.
This finding suggests that carefully targeted deactivation can be more
effective than completely removing AI mediation, offering a more nuanced
and potentially encouraging perspective on the management of
AI-mediated communication.

\section{Conclusions}\label{sec:conclusion}

We developed an optimization framework for mitigating polarization and disagreement in AI-mediated communication. 
Our work opens several promising directions for future research.
Beyond the AI-mediation deactivation problem, it would be interesting to
study more flexible forms of intervention. For example, one could consider
an AI-mediation \emph{attenuation} problem, in which the platform reduces, rather
than completely disables, the strength of AI-mediated extremization 
under a budget constraint. This extension naturally leads
to a continuous optimization problem and may require different
algorithmic techniques.
Another important direction is to extend our framework to settings with limited or unknown information, 
as studied in recent work~\cite{Chen+18,Chaitanya+24,Cinus+25,Cinus+25_2}.
More broadly, future work could model the roles of AI systems beyond
message mediation. AI systems not only transform human-generated messages
but also participate directly in online discussions as autonomous agents
or AI bots~\cite{Hajli+22,Sundar20}. Developing opinion-dynamics models that capture interactions
between humans and such AI agents, and designing algorithmic interventions
to mitigate the resulting harmful collective outcomes, are important directions.

\clearpage
\balance
\bibliographystyle{ACM-Reference-Format}
\bibliography{main}


\begin{thebibliography}{54}


\ifx \showCODEN    \undefined \def \showCODEN     #1{\unskip}     \fi
\ifx \showISBNx    \undefined \def \showISBNx     #1{\unskip}     \fi
\ifx \showISBNxiii \undefined \def \showISBNxiii  #1{\unskip}     \fi
\ifx \showISSN     \undefined \def \showISSN      #1{\unskip}     \fi
\ifx \showLCCN     \undefined \def \showLCCN      #1{\unskip}     \fi
\ifx \shownote     \undefined \def \shownote      #1{#1}          \fi
\ifx \showarticletitle \undefined \def \showarticletitle #1{#1}   \fi
\ifx \showURL      \undefined \def \showURL       {\relax}        \fi
\providecommand\bibfield[2]{#2}
\providecommand\bibinfo[2]{#2}
\providecommand\natexlab[1]{#1}
\providecommand\showeprint[2][]{arXiv:#2}
\makeatletter
\@ifundefined{NAT@parse@date}{}{\let\NAT@parse@date@orig\NAT@parse@date}
\@ifundefined{NAT@parse@date}{}{\def\NAT@parse@date#1#2#3#4#5#6@@{\NAT@parse@date@orig#1#2#3#4#5#6@@\def\NAT@tempyear{0000}\def\NAT@tempexlab{{?}}\ifx\NAT@year\NAT@tempyear\ifx\NAT@exlab\NAT@tempexlab\def\NAT@date{[n.\,d.]}\else\edef\NAT@date{[n.\,d.]\NAT@exlab}\fi\fi}}
\makeatother

\bibitem[Bail(2021)]%
        {Bail22}
\bibfield{author}{\bibinfo{person}{Chris Bail}.}
  \bibinfo{year}{2021}\natexlab{}.
\newblock \bibinfo{booktitle}{\emph{Breaking the Social Media Prism: How to
  Make Our Platforms Less Polarizing}}.
\newblock \bibinfo{publisher}{Princeton University Press}.
\newblock
\href{https://doi.org/10.2307/j.ctv18zhdhg}{doi:\nolinkurl{10.2307/j.ctv18zhdhg}}


\bibitem[Berinde(2007)]%
        {Berinde07}
\bibfield{author}{\bibinfo{person}{Vasile Berinde}.}
  \bibinfo{year}{2007}\natexlab{}.
\newblock \bibinfo{booktitle}{\emph{Iterative Approximation of Fixed Points}}.
  \bibinfo{series}{Lecture Notes in Mathematics}, Vol.~\bibinfo{volume}{1912}.
\newblock \bibinfo{publisher}{Springer}.
\newblock
\href{https://doi.org/10.1007/978-3-540-72234-2}{doi:\nolinkurl{10.1007/978-3-540-72234-2}}


\bibitem[Bhalla et~al\mbox{.}(2025)]%
        {Bhalla+25}
\bibfield{author}{\bibinfo{person}{Nikita Bhalla}, \bibinfo{person}{Adam
  Lechowicz}, {and} \bibinfo{person}{Cameron Musco}.}
  \bibinfo{year}{2025}\natexlab{}.
\newblock \showarticletitle{Local edge dynamics and opinion polarization}.
\newblock \bibinfo{journal}{\emph{ACM Trans. Intell. Syst. Technol.}}
  \bibinfo{volume}{16}, \bibinfo{number}{5}, Article \bibinfo{articleno}{100}
  (\bibinfo{year}{2025}).
\newblock
\href{https://doi.org/10.1145/3709006}{doi:\nolinkurl{10.1145/3709006}}


\bibitem[Bindel et~al\mbox{.}(2015)]%
        {Bindel+15}
\bibfield{author}{\bibinfo{person}{David Bindel}, \bibinfo{person}{Jon
  Kleinberg}, {and} \bibinfo{person}{Sigal Oren}.}
  \bibinfo{year}{2015}\natexlab{}.
\newblock \showarticletitle{How bad is forming your own opinion?}
\newblock \bibinfo{journal}{\emph{Games Econ. Behav.}}  \bibinfo{volume}{92}
  (\bibinfo{year}{2015}), \bibinfo{pages}{248--265}.
\newblock
\href{https://doi.org/10.1016/j.geb.2014.06.004}{doi:\nolinkurl{10.1016/j.geb.2014.06.004}}


\bibitem[Border(1985)]%
        {Border85}
\bibfield{author}{\bibinfo{person}{Kim~C. Border}.}
  \bibinfo{year}{1985}\natexlab{}.
\newblock \bibinfo{booktitle}{\emph{Fixed Point Theorems with Applications to
  Economics and Game Theory}}.
\newblock \bibinfo{publisher}{Cambridge University Press}.
\newblock
\href{https://doi.org/10.1017/CBO9780511625756}{doi:\nolinkurl{10.1017/CBO9780511625756}}


\bibitem[Chaitanya et~al\mbox{.}(2024)]%
        {Chaitanya+24}
\bibfield{author}{\bibinfo{person}{Meher Chaitanya}, \bibinfo{person}{Adarsh
  Barik}, {and} \bibinfo{person}{Jean Honorio}.}
  \bibinfo{year}{2024}\natexlab{}.
\newblock \showarticletitle{An SDP formulation for minimizing $p$-th order
  controversy with unknown initial opinions}. In
  \bibinfo{booktitle}{\emph{COMPLEX NETWORKS~'24}}. \bibinfo{pages}{293--304}.
\newblock
\href{https://doi.org/10.1007/978-3-031-82431-9_24}{doi:\nolinkurl{10.1007/978-3-031-82431-9_24}}


\bibitem[Chen and Rácz(2022)]%
        {Chen+22_2}
\bibfield{author}{\bibinfo{person}{Mayee~F. Chen} {and}
  \bibinfo{person}{Miklós~Z. Rácz}.} \bibinfo{year}{2022}\natexlab{}.
\newblock \showarticletitle{An adversarial model of network disruption:
  Maximizing disagreement and polarization in social networks}.
\newblock \bibinfo{journal}{\emph{IEEE Trans. Netw. Sci. Eng.}}
  \bibinfo{volume}{9}, \bibinfo{number}{2} (\bibinfo{year}{2022}),
  \bibinfo{pages}{728--739}.
\newblock
\href{https://doi.org/10.1109/TNSE.2021.3131416}{doi:\nolinkurl{10.1109/TNSE.2021.3131416}}


\bibitem[Chen et~al\mbox{.}(2018)]%
        {Chen+18}
\bibfield{author}{\bibinfo{person}{Xi Chen}, \bibinfo{person}{Jefrey Lijffijt},
  {and} \bibinfo{person}{Tijl De~Bie}.} \bibinfo{year}{2018}\natexlab{}.
\newblock \showarticletitle{Quantifying and minimizing risk of conflict in
  social networks}. In \bibinfo{booktitle}{\emph{KDD~'18}}.
  \bibinfo{pages}{1197–1205}.
\newblock
\href{https://doi.org/10.1145/3219819.3220074}{doi:\nolinkurl{10.1145/3219819.3220074}}


\bibitem[Cinus et~al\mbox{.}(2023)]%
        {Cinus+23}
\bibfield{author}{\bibinfo{person}{Federico Cinus}, \bibinfo{person}{Aristides
  Gionis}, {and} \bibinfo{person}{Francesco Bonchi}.}
  \bibinfo{year}{2023}\natexlab{}.
\newblock \showarticletitle{Rebalancing social feed to minimize polarization
  and disagreement}. In \bibinfo{booktitle}{\emph{CIKM~'23}}.
  \bibinfo{pages}{369–378}.
\newblock
\href{https://doi.org/10.1145/3583780.3615025}{doi:\nolinkurl{10.1145/3583780.3615025}}


\bibitem[Cinus et~al\mbox{.}(2026)]%
        {Cinus+25_2}
\bibfield{author}{\bibinfo{person}{Federico Cinus}, \bibinfo{person}{Yuko
  Kuroki}, \bibinfo{person}{Atsushi Miyauchi}, {and} \bibinfo{person}{Francesco
  Bonchi}.} \bibinfo{year}{2026}\natexlab{}.
\newblock \showarticletitle{Online minimization of polarization and
  disagreement via low-rank matrix bandits}. In
  \bibinfo{booktitle}{\emph{ICLR~'26}}.
\newblock


\bibitem[Cinus et~al\mbox{.}(2025)]%
        {Cinus+25}
\bibfield{author}{\bibinfo{person}{Federico Cinus}, \bibinfo{person}{Atsushi
  Miyauchi}, \bibinfo{person}{Yuko Kuroki}, {and} \bibinfo{person}{Francesco
  Bonchi}.} \bibinfo{year}{2025}\natexlab{}.
\newblock \showarticletitle{Minimizing polarization and disagreement in the
  Friedkin--Johnsen model with unknown innate opinions}. In
  \bibinfo{booktitle}{\emph{IJCAI~'25}}. \bibinfo{pages}{7365--7373}.
\newblock
\href{https://doi.org/10.24963/ijcai.2025/819}{doi:\nolinkurl{10.24963/ijcai.2025/819}}


\bibitem[Coppolillo et~al\mbox{.}(2025)]%
        {Coppolillo+25}
\bibfield{author}{\bibinfo{person}{Erica Coppolillo}, \bibinfo{person}{Federico
  Cinus}, \bibinfo{person}{Marco Minici}, \bibinfo{person}{Francesco Bonchi},
  {and} \bibinfo{person}{Giuseppe Manco}.} \bibinfo{year}{2025}\natexlab{}.
\newblock \showarticletitle{Engagement-driven content generation with large
  language models}. In \bibinfo{booktitle}{\emph{KDD~'25}}.
  \bibinfo{pages}{369–379}.
\newblock
\href{https://doi.org/10.1145/3711896.3736932}{doi:\nolinkurl{10.1145/3711896.3736932}}


\bibitem[DeGroot(1974)]%
        {DeGroot74}
\bibfield{author}{\bibinfo{person}{Morris~H. DeGroot}.}
  \bibinfo{year}{1974}\natexlab{}.
\newblock \showarticletitle{Reaching a consensus}.
\newblock \bibinfo{journal}{\emph{J. Amer. Statist. Assoc.}}
  \bibinfo{volume}{69}, \bibinfo{number}{345} (\bibinfo{year}{1974}),
  \bibinfo{pages}{118--121}.
\newblock


\bibitem[Fiedler(1973)]%
        {Fiedler73}
\bibfield{author}{\bibinfo{person}{Miroslav Fiedler}.}
  \bibinfo{year}{1973}\natexlab{}.
\newblock \showarticletitle{Algebraic connectivity of graphs}.
\newblock \bibinfo{journal}{\emph{Czechoslovak Math. J.}} \bibinfo{volume}{23},
  \bibinfo{number}{2} (\bibinfo{year}{1973}), \bibinfo{pages}{298--305}.
\newblock
\href{https://doi.org/10.21136/CMJ.1973.101168}{doi:\nolinkurl{10.21136/CMJ.1973.101168}}


\bibitem[Friedkin and Johnsen(1999)]%
        {Friedkin+99}
\bibfield{author}{\bibinfo{person}{Noah~E. Friedkin} {and}
  \bibinfo{person}{Eugene~C. Johnsen}.} \bibinfo{year}{1999}\natexlab{}.
\newblock \showarticletitle{Social influence networks and opinion change}.
\newblock \bibinfo{journal}{\emph{Adv. Group Process.}} \bibinfo{volume}{16},
  \bibinfo{number}{1} (\bibinfo{year}{1999}), \bibinfo{pages}{1--29}.
\newblock


\bibitem[Gainous and Wagner(2013)]%
        {Gainous+13}
\bibfield{author}{\bibinfo{person}{Jason Gainous} {and}
  \bibinfo{person}{Kevin~M. Wagner}.} \bibinfo{year}{2013}\natexlab{}.
\newblock \bibinfo{booktitle}{\emph{Tweeting to Power: {T}he Social Media
  Revolution in American Politics}}.
\newblock \bibinfo{publisher}{Oxford University Press}.
\newblock
\href{https://doi.org/10.1093/acprof:oso/9780199965076.001.0001}{doi:\nolinkurl{10.1093/acprof:oso/9780199965076.001.0001}}


\bibitem[Gaitonde et~al\mbox{.}(2020)]%
        {Gaitonde+20}
\bibfield{author}{\bibinfo{person}{Jason Gaitonde}, \bibinfo{person}{Jon
  Kleinberg}, {and} \bibinfo{person}{\'{E}va Tardos}.}
  \bibinfo{year}{2020}\natexlab{}.
\newblock \showarticletitle{Adversarial perturbations of opinion dynamics in
  networks}. In \bibinfo{booktitle}{\emph{EC~'20}}. \bibinfo{pages}{471–472}.
\newblock
\href{https://doi.org/10.1145/3391403.3399490}{doi:\nolinkurl{10.1145/3391403.3399490}}


\bibitem[Gao et~al\mbox{.}(2025)]%
        {Gao+25}
\bibfield{author}{\bibinfo{person}{Yanping Gao}, \bibinfo{person}{Junyao Sun},
  {and} \bibinfo{person}{Weijing Zhang}.} \bibinfo{year}{2025}\natexlab{}.
\newblock \showarticletitle{Opinion dynamics in social networks with limited
  information: {M}odelling and analysis}.
\newblock \bibinfo{journal}{\emph{J. Franklin Inst.}} \bibinfo{volume}{362},
  \bibinfo{number}{12} (\bibinfo{year}{2025}), \bibinfo{pages}{107869}.
\newblock
\href{https://doi.org/10.1016/j.jfranklin.2025.107869}{doi:\nolinkurl{10.1016/j.jfranklin.2025.107869}}


\bibitem[Garey and Johnson(2002)]%
        {Garey+02}
\bibfield{author}{\bibinfo{person}{Michael~R. Garey} {and}
  \bibinfo{person}{David~S. Johnson}.} \bibinfo{year}{2002}\natexlab{}.
\newblock \bibinfo{booktitle}{\emph{Computers and Intractability: A Guide to
  the Theory of NP-Completeness}}.
\newblock \bibinfo{publisher}{W. H. Freeman and Company}.
\newblock
\href{https://doi.org/10.2307/2273574}{doi:\nolinkurl{10.2307/2273574}}


\bibitem[Gionis et~al\mbox{.}(2013)]%
        {Gionis+13}
\bibfield{author}{\bibinfo{person}{Aristides Gionis}, \bibinfo{person}{Evimaria
  Terzi}, {and} \bibinfo{person}{Panayiotis Tsaparas}.}
  \bibinfo{year}{2013}\natexlab{}.
\newblock \showarticletitle{Opinion maximization in social networks}. In
  \bibinfo{booktitle}{\emph{SDM~'13}}. \bibinfo{pages}{387--395}.
\newblock
\href{https://doi.org/10.1137/1.9781611972832.43}{doi:\nolinkurl{10.1137/1.9781611972832.43}}


\bibitem[Hajli et~al\mbox{.}(2022)]%
        {Hajli+22}
\bibfield{author}{\bibinfo{person}{Nick Hajli}, \bibinfo{person}{Usman Saeed},
  \bibinfo{person}{Mina Tajvidi}, {and} \bibinfo{person}{Farid Shirazi}.}
  \bibinfo{year}{2022}\natexlab{}.
\newblock \showarticletitle{Social bots and the spread of disinformation in
  social media: The challenges of artificial intelligence}.
\newblock \bibinfo{journal}{\emph{Br. J. Manag.}} \bibinfo{volume}{33},
  \bibinfo{number}{3} (\bibinfo{year}{2022}), \bibinfo{pages}{1238--1253}.
\newblock
\href{https://doi.org/10.1111/1467-8551.12554}{doi:\nolinkurl{10.1111/1467-8551.12554}}


\bibitem[Hancock et~al\mbox{.}(2020)]%
        {Hancock+20}
\bibfield{author}{\bibinfo{person}{Jeffrey~T. Hancock}, \bibinfo{person}{Mor
  Naaman}, {and} \bibinfo{person}{Karen Levy}.}
  \bibinfo{year}{2020}\natexlab{}.
\newblock \showarticletitle{AI-mediated communication: {D}efinition, research
  agenda, and ethical considerations}.
\newblock \bibinfo{journal}{\emph{J. Comput.-Mediat. Commun.}}
  \bibinfo{volume}{25}, \bibinfo{number}{1} (\bibinfo{year}{2020}),
  \bibinfo{pages}{89--100}.
\newblock
\href{https://doi.org/10.1093/jcmc/zmz022}{doi:\nolinkurl{10.1093/jcmc/zmz022}}


\bibitem[Hartman et~al\mbox{.}(2022)]%
        {Hartman+22}
\bibfield{author}{\bibinfo{person}{Rachel Hartman}, \bibinfo{person}{Will
  Blakey}, \bibinfo{person}{Jake Womick}, \bibinfo{person}{Chris Bail},
  \bibinfo{person}{Eli~J. Finkel}, \bibinfo{person}{Hahrie Han},
  \bibinfo{person}{John Sarrouf}, \bibinfo{person}{Juliana Schroeder},
  \bibinfo{person}{Paschal Sheeran}, \bibinfo{person}{Jay~J. Van~Bavel},
  \bibinfo{person}{Robb Willer}, {and} \bibinfo{person}{Kurt Gray}.}
  \bibinfo{year}{2022}\natexlab{}.
\newblock \showarticletitle{Interventions to reduce partisan animosity}.
\newblock \bibinfo{journal}{\emph{Nat. Hum. Behav.}} \bibinfo{volume}{6},
  \bibinfo{number}{9} (\bibinfo{year}{2022}), \bibinfo{pages}{1194--1205}.
\newblock
\href{https://doi.org/10.1038/s41562-022-01442-3}{doi:\nolinkurl{10.1038/s41562-022-01442-3}}


\bibitem[Hegselmann and Krause(2002)]%
        {Hegselmann+02}
\bibfield{author}{\bibinfo{person}{Rainer Hegselmann} {and}
  \bibinfo{person}{Ulrich Krause}.} \bibinfo{year}{2002}\natexlab{}.
\newblock \showarticletitle{Opinion dynamics and bounded confidence models,
  analysis, and simulation}.
\newblock \bibinfo{journal}{\emph{J. Artif. Soc. Soc. Simul.}}
  \bibinfo{volume}{5}, \bibinfo{number}{3} (\bibinfo{year}{2002}).
\newblock


\bibitem[Interian et~al\mbox{.}(2021)]%
        {Interian+21}
\bibfield{author}{\bibinfo{person}{Ruben Interian}, \bibinfo{person}{Jorge~R.
  Moreno}, {and} \bibinfo{person}{Celso~C. Ribeiro}.}
  \bibinfo{year}{2021}\natexlab{}.
\newblock \showarticletitle{Polarization reduction by minimum-cardinality edge
  additions: Complexity and integer programming approaches}.
\newblock \bibinfo{journal}{\emph{Int. Trans. Oper. Res.}}
  \bibinfo{volume}{28}, \bibinfo{number}{3} (\bibinfo{year}{2021}),
  \bibinfo{pages}{1242--1264}.
\newblock
\href{https://doi.org/10.1111/itor.12854}{doi:\nolinkurl{10.1111/itor.12854}}


\bibitem[Kempe et~al\mbox{.}(2015)]%
        {Kempe+15}
\bibfield{author}{\bibinfo{person}{David Kempe}, \bibinfo{person}{Jon
  Kleinberg}, {and} \bibinfo{person}{{\'E}va Tardos}.}
  \bibinfo{year}{2015}\natexlab{}.
\newblock \showarticletitle{Maximizing the spread of influence through a social
  network}.
\newblock \bibinfo{journal}{\emph{Theory Comput.}}  \bibinfo{volume}{11}
  (\bibinfo{year}{2015}), \bibinfo{pages}{105--147}.
\newblock
\href{https://doi.org/10.4086/toc.2015.v011a004}{doi:\nolinkurl{10.4086/toc.2015.v011a004}}


\bibitem[Kreps and Kriner(2023)]%
        {Kreps+23}
\bibfield{author}{\bibinfo{person}{Sarah Kreps} {and} \bibinfo{person}{Doug
  Kriner}.} \bibinfo{year}{2023}\natexlab{}.
\newblock \showarticletitle{How {AI} threatens democracy}.
\newblock \bibinfo{journal}{\emph{J. Democr.}} \bibinfo{volume}{34},
  \bibinfo{number}{4} (\bibinfo{year}{2023}), \bibinfo{pages}{122--131}.
\newblock


\bibitem[K{\"u}hne et~al\mbox{.}(2025)]%
        {Kuhne+25}
\bibfield{author}{\bibinfo{person}{Marino K{\"u}hne},
  \bibinfo{person}{Panagiotis~D. Grontas}, \bibinfo{person}{Giulia
  De~Pasquale}, \bibinfo{person}{Giuseppe Belgioioso}, \bibinfo{person}{Florian
  D{\"o}rfler}, {and} \bibinfo{person}{John Lygeros}.}
  \bibinfo{year}{2025}\natexlab{}.
\newblock \showarticletitle{Optimizing social network interventions via
  hypergradient-based recommender system design}. In
  \bibinfo{booktitle}{\emph{ICML~'25}}.
\newblock


\bibitem[Li and Zhao(2021)]%
        {Li+21}
\bibfield{author}{\bibinfo{person}{Yuejiang Li} {and} \bibinfo{person}{Hong
  Zhao}.} \bibinfo{year}{2021}\natexlab{}.
\newblock \showarticletitle{Evaluation and control of opinion polarization and
  disagreement: A review}.
\newblock \bibinfo{journal}{\emph{Int. J. Crowd Sci.}} \bibinfo{volume}{5},
  \bibinfo{number}{2} (\bibinfo{year}{2021}), \bibinfo{pages}{114--128}.
\newblock
\href{https://doi.org/10.1108/IJCS-02-2021-0003}{doi:\nolinkurl{10.1108/IJCS-02-2021-0003}}


\bibitem[Lim and Bentley(2022)]%
        {Lim+22}
\bibfield{author}{\bibinfo{person}{Soo~Ling Lim} {and}
  \bibinfo{person}{Peter~J. Bentley}.} \bibinfo{year}{2022}\natexlab{}.
\newblock \showarticletitle{Opinion amplification causes extreme polarization
  in social networks}.
\newblock \bibinfo{journal}{\emph{Sci. Rep.}} \bibinfo{volume}{12},
  \bibinfo{number}{1} (\bibinfo{year}{2022}), \bibinfo{pages}{18131}.
\newblock
\href{https://doi.org/10.1038/s41598-022-22856-z}{doi:\nolinkurl{10.1038/s41598-022-22856-z}}


\bibitem[Martins(2008)]%
        {Martins08}
\bibfield{author}{\bibinfo{person}{Andr{\'e} C.~R. Martins}.}
  \bibinfo{year}{2008}\natexlab{}.
\newblock \showarticletitle{Continuous opinions and discrete actions in opinion
  dynamics problems}.
\newblock \bibinfo{journal}{\emph{Int. J. Mod. Phys. C}} \bibinfo{volume}{19},
  \bibinfo{number}{04} (\bibinfo{year}{2008}), \bibinfo{pages}{617--624}.
\newblock
\href{https://doi.org/10.1142/S0129183108012339}{doi:\nolinkurl{10.1142/S0129183108012339}}


\bibitem[Marumo et~al\mbox{.}(2021)]%
        {Marumo+21}
\bibfield{author}{\bibinfo{person}{Naoki Marumo}, \bibinfo{person}{Atsushi
  Miyauchi}, \bibinfo{person}{Akiko Takeda}, {and} \bibinfo{person}{Akira
  Tanaka}.} \bibinfo{year}{2021}\natexlab{}.
\newblock \showarticletitle{A projected gradient method for opinion
  optimization with limited changes of susceptibility to persuasion}. In
  \bibinfo{booktitle}{\emph{CIKM~'21}}. \bibinfo{pages}{1274--1283}.
\newblock
\href{https://doi.org/10.1145/3459637.3482408}{doi:\nolinkurl{10.1145/3459637.3482408}}


\bibitem[Matakos et~al\mbox{.}(2017)]%
        {Matakos+17}
\bibfield{author}{\bibinfo{person}{Antonis Matakos}, \bibinfo{person}{Evimaria
  Terzi}, {and} \bibinfo{person}{Panayiotis Tsaparas}.}
  \bibinfo{year}{2017}\natexlab{}.
\newblock \showarticletitle{Measuring and moderating opinion polarization in
  social networks}.
\newblock \bibinfo{journal}{\emph{Data Min. Knowl. Discov.}}
  \bibinfo{volume}{31} (\bibinfo{year}{2017}), \bibinfo{pages}{1480--1505}.
\newblock
\href{https://doi.org/10.1007/s10618-017-0527-9}{doi:\nolinkurl{10.1007/s10618-017-0527-9}}


\bibitem[Miyauchi et~al\mbox{.}(2026)]%
        {Miyauchi+26}
\bibfield{author}{\bibinfo{person}{Atsushi Miyauchi}, \bibinfo{person}{Yuko
  Kuroki}, \bibinfo{person}{Federico Cinus}, \bibinfo{person}{Stefan Neumann},
  {and} \bibinfo{person}{Francesco Bonchi}.} \bibinfo{year}{2026}\natexlab{}.
\newblock \showarticletitle{A survey on algorithmic interventions in opinion
  dynamics}.
\newblock \bibinfo{journal}{\emph{arXiv:2603.10756}} (\bibinfo{year}{2026}).
\newblock
\href{https://doi.org/10.48550/arXiv.2603.10756}{doi:\nolinkurl{10.48550/arXiv.2603.10756}}


\bibitem[M{\o}ller et~al\mbox{.}(2026)]%
        {Moller+26}
\bibfield{author}{\bibinfo{person}{Anders~Giovanni M{\o}ller},
  \bibinfo{person}{Daniel~M. Romero}, \bibinfo{person}{David Jurgens}, {and}
  \bibinfo{person}{Luca~Maria Aiello}.} \bibinfo{year}{2026}\natexlab{}.
\newblock \showarticletitle{The impact of generative {AI} on social media: {A}n
  experimental study}.
\newblock \bibinfo{journal}{\emph{Sci. Rep.}} \bibinfo{volume}{16},
  \bibinfo{number}{1} (\bibinfo{year}{2026}), \bibinfo{pages}{9376}.
\newblock
\href{https://doi.org/10.1038/s41598-026-40110-8}{doi:\nolinkurl{10.1038/s41598-026-40110-8}}


\bibitem[Musco et~al\mbox{.}(2018)]%
        {Musco+18}
\bibfield{author}{\bibinfo{person}{Cameron Musco}, \bibinfo{person}{Christopher
  Musco}, {and} \bibinfo{person}{Charalampos~E. Tsourakakis}.}
  \bibinfo{year}{2018}\natexlab{}.
\newblock \showarticletitle{Minimizing polarization and disagreement in social
  networks}. In \bibinfo{booktitle}{\emph{The ACM Web Conference~'18}}.
  \bibinfo{pages}{369–378}.
\newblock
\href{https://doi.org/10.1145/3178876.3186103}{doi:\nolinkurl{10.1145/3178876.3186103}}


\bibitem[Peterson(2025)]%
        {Peterson+25}
\bibfield{author}{\bibinfo{person}{Andrew~J. Peterson}.}
  \bibinfo{year}{2025}\natexlab{}.
\newblock \showarticletitle{AI and the problem of knowledge collapse}.
\newblock \bibinfo{journal}{\emph{AI Soc.}} \bibinfo{volume}{40},
  \bibinfo{number}{5} (\bibinfo{year}{2025}), \bibinfo{pages}{3249--3269}.
\newblock
\href{https://doi.org/10.1007/s00146-024-02173-x}{doi:\nolinkurl{10.1007/s00146-024-02173-x}}


\bibitem[Rossi and Ahmed(2015)]%
        {Rossi+15}
\bibfield{author}{\bibinfo{person}{Ryan~A. Rossi} {and}
  \bibinfo{person}{Nesreen~K. Ahmed}.} \bibinfo{year}{2015}\natexlab{}.
\newblock \showarticletitle{The network data repository with interactive graph
  analytics and visualization}. In \bibinfo{booktitle}{\emph{AAAI~'15}}.
  \bibinfo{pages}{4292--4293}.
\newblock
\urldef\tempurl%
\url{http://networkrepository.com}
\showURL{%
\tempurl}


\bibitem[Saad and Schultz(1986)]%
        {Saad+86}
\bibfield{author}{\bibinfo{person}{Youcef Saad} {and}
  \bibinfo{person}{Martin~H. Schultz}.} \bibinfo{year}{1986}\natexlab{}.
\newblock \showarticletitle{{GMRES}: {A} generalized minimal residual algorithm
  for solving nonsymmetric linear systems}.
\newblock \bibinfo{journal}{\emph{SIAM J. Sci. Statist. Comput.}}
  \bibinfo{volume}{7}, \bibinfo{number}{3} (\bibinfo{year}{1986}),
  \bibinfo{pages}{856--869}.
\newblock
\href{https://doi.org/10.1137/0907058}{doi:\nolinkurl{10.1137/0907058}}


\bibitem[Shah et~al\mbox{.}(2024)]%
        {Shah+24}
\bibfield{author}{\bibinfo{person}{Siddhant~Bikram Shah},
  \bibinfo{person}{Surendrabikram Thapa}, \bibinfo{person}{Ashish Acharya},
  \bibinfo{person}{Kritesh Rauniyar}, \bibinfo{person}{Sweta Poudel},
  \bibinfo{person}{Sandesh Jain}, \bibinfo{person}{Anum Masood}, {and}
  \bibinfo{person}{Usman Naseem}.} \bibinfo{year}{2024}\natexlab{}.
\newblock \showarticletitle{Navigating the web of disinformation and
  misinformation: {L}arge language models as double-edged swords}.
\newblock \bibinfo{journal}{\emph{IEEE Access}} (\bibinfo{year}{2024}).
\newblock
\href{https://doi.org/10.1109/ACCESS.2024.3406644}{doi:\nolinkurl{10.1109/ACCESS.2024.3406644}}


\bibitem[Summerfield et~al\mbox{.}(2025)]%
        {Summerfield+25}
\bibfield{author}{\bibinfo{person}{Christopher Summerfield},
  \bibinfo{person}{Lisa~P. Argyle}, \bibinfo{person}{Michiel Bakker},
  \bibinfo{person}{Teddy Collins}, \bibinfo{person}{Esin Durmus},
  \bibinfo{person}{Tyna Eloundou}, \bibinfo{person}{Iason Gabriel},
  \bibinfo{person}{Deep Ganguli}, \bibinfo{person}{Kobi Hackenburg},
  \bibinfo{person}{Gillian~K. Hadfield}, \bibinfo{person}{Luke Hewitt},
  \bibinfo{person}{Saffron Huang}, \bibinfo{person}{Hélène Landemore},
  \bibinfo{person}{Nahema Marchal}, \bibinfo{person}{Aviv Ovadya},
  \bibinfo{person}{Ariel Procaccia}, \bibinfo{person}{Mathias Risse},
  \bibinfo{person}{Bruce Schneier}, \bibinfo{person}{Elizabeth Seger},
  \bibinfo{person}{Divya Siddarth}, \bibinfo{person}{Henrik Skaug~Sætra},
  \bibinfo{person}{Michael~Henry Tessler}, {and} \bibinfo{person}{Matthew
  Botvinick}.} \bibinfo{year}{2025}\natexlab{}.
\newblock \showarticletitle{The impact of advanced {AI} systems on democracy}.
\newblock \bibinfo{journal}{\emph{Nat. Hum. Behav.}} \bibinfo{volume}{9},
  \bibinfo{number}{12} (\bibinfo{year}{2025}), \bibinfo{pages}{2420--2430}.
\newblock
\href{https://doi.org/10.1038/s41562-025-02309-z}{doi:\nolinkurl{10.1038/s41562-025-02309-z}}


\bibitem[Sundar(2020)]%
        {Sundar20}
\bibfield{author}{\bibinfo{person}{S.~Shyam Sundar}.}
  \bibinfo{year}{2020}\natexlab{}.
\newblock \showarticletitle{Rise of machine agency: A framework for studying
  the psychology of human–AI interaction (HAII)}.
\newblock \bibinfo{journal}{\emph{J. Comput.-Mediat. Commun.}}
  \bibinfo{volume}{25}, \bibinfo{number}{1} (\bibinfo{year}{2020}),
  \bibinfo{pages}{74--88}.
\newblock
\href{https://doi.org/10.1093/jcmc/zmz026}{doi:\nolinkurl{10.1093/jcmc/zmz026}}


\bibitem[Thapa et~al\mbox{.}(2025)]%
        {Thapa+25}
\bibfield{author}{\bibinfo{person}{Surendrabikram Thapa},
  \bibinfo{person}{Shuvam Shiwakoti}, \bibinfo{person}{Siddhant~Bikram Shah},
  \bibinfo{person}{Surabhi Adhikari}, \bibinfo{person}{Hariram Veeramani},
  \bibinfo{person}{Mehwish Nasim}, {and} \bibinfo{person}{Usman Naseem}.}
  \bibinfo{year}{2025}\natexlab{}.
\newblock \showarticletitle{Large language models (LLM) in computational social
  science: {P}rospects, current state, and challenges}.
\newblock \bibinfo{journal}{\emph{Soc. Netw. Anal. Min.}} \bibinfo{volume}{15},
  \bibinfo{number}{1} (\bibinfo{year}{2025}), \bibinfo{pages}{4}.
\newblock
\href{https://doi.org/10.1007/s13278-025-01428-9}{doi:\nolinkurl{10.1007/s13278-025-01428-9}}


\bibitem[Tsirtsis et~al\mbox{.}(2026)]%
        {Tsirtsis+26}
\bibfield{author}{\bibinfo{person}{Stratis Tsirtsis}, \bibinfo{person}{Kai
  Rawal}, \bibinfo{person}{Chris Russell}, \bibinfo{person}{Brent Mittelstadt},
  {and} \bibinfo{person}{Sandra Wachter}.} \bibinfo{year}{2026}\natexlab{}.
\newblock \showarticletitle{AI-mediated communication can steer collective
  opinion}.
\newblock \bibinfo{journal}{\emph{arXiv:2605.16245}} (\bibinfo{year}{2026}).
\newblock
\newblock
\shownote{To appear at \textit{NeurIPS~'26}}.


\bibitem[Tu et~al\mbox{.}(2023)]%
        {Tu+23}
\bibfield{author}{\bibinfo{person}{Sijing Tu}, \bibinfo{person}{Stefan
  Neumann}, {and} \bibinfo{person}{Aristides Gionis}.}
  \bibinfo{year}{2023}\natexlab{}.
\newblock \showarticletitle{Adversaries with limited information in the
  Friedkin--Johnsen model}. In \bibinfo{booktitle}{\emph{KDD~'23}}.
  \bibinfo{pages}{2201–2210}.
\newblock
\href{https://doi.org/10.1145/3580305.3599255}{doi:\nolinkurl{10.1145/3580305.3599255}}


\bibitem[Van~der Vorst(1992)]%
        {vanderVorst92}
\bibfield{author}{\bibinfo{person}{Henk~A. Van~der Vorst}.}
  \bibinfo{year}{1992}\natexlab{}.
\newblock \showarticletitle{Bi-{CGSTAB}: {A} fast and smoothly converging
  variant of {B}i-{CG} for the solution of nonsymmetric linear systems}.
\newblock \bibinfo{journal}{\emph{SIAM J. Sci. Statist. Comput.}}
  \bibinfo{volume}{13}, \bibinfo{number}{2} (\bibinfo{year}{1992}),
  \bibinfo{pages}{631--644}.
\newblock
\href{https://doi.org/10.1137/0913035}{doi:\nolinkurl{10.1137/0913035}}


\bibitem[Van~Dijck and Poell(2013)]%
        {Van+13}
\bibfield{author}{\bibinfo{person}{Jos{\'e} Van~Dijck} {and}
  \bibinfo{person}{Thomas Poell}.} \bibinfo{year}{2013}\natexlab{}.
\newblock \showarticletitle{Understanding social media logic}.
\newblock \bibinfo{journal}{\emph{Media Commun.}} \bibinfo{volume}{1},
  \bibinfo{number}{1} (\bibinfo{year}{2013}), \bibinfo{pages}{2--14}.
\newblock
\href{https://doi.org/10.17645/mac.v1i1.70}{doi:\nolinkurl{10.17645/mac.v1i1.70}}


\bibitem[Wachter et~al\mbox{.}(2024)]%
        {Wachter+24}
\bibfield{author}{\bibinfo{person}{Sandra Wachter}, \bibinfo{person}{Brent
  Mittelstadt}, {and} \bibinfo{person}{Chris Russell}.}
  \bibinfo{year}{2024}\natexlab{}.
\newblock \showarticletitle{Do large language models have a legal duty to tell
  the truth?}
\newblock \bibinfo{journal}{\emph{R. Soc. Open Sci.}} \bibinfo{volume}{11},
  \bibinfo{number}{8} (\bibinfo{year}{2024}), \bibinfo{pages}{240197}.
\newblock
\href{https://doi.org/10.1098/rsos.240197}{doi:\nolinkurl{10.1098/rsos.240197}}


\bibitem[Xing et~al\mbox{.}(2026)]%
        {Xing+26}
\bibfield{author}{\bibinfo{person}{Yu Xing}, \bibinfo{person}{Aneesh Raghavan},
  \bibinfo{person}{Michael~T. Schaub}, {and} \bibinfo{person}{Karl~H.
  Johansson}.} \bibinfo{year}{2026}\natexlab{}.
\newblock \showarticletitle{Approximate simulation-based verification of
  compatibility of the Friedkin--Johnsen model with binary observations}.
\newblock \bibinfo{journal}{\emph{arXiv:2604.05196}} (\bibinfo{year}{2026}).
\newblock
\href{https://doi.org/10.48550/arXiv.2604.05196}{doi:\nolinkurl{10.48550/arXiv.2604.05196}}


\bibitem[Yi and Patterson(2020)]%
        {Yi+20}
\bibfield{author}{\bibinfo{person}{Yuhao Yi} {and} \bibinfo{person}{Stacy
  Patterson}.} \bibinfo{year}{2020}\natexlab{}.
\newblock \showarticletitle{Disagreement and polarization in two-party social
  networks}.
\newblock \bibinfo{journal}{\emph{IFAC-PapersOnLine}} \bibinfo{volume}{53},
  \bibinfo{number}{2} (\bibinfo{year}{2020}), \bibinfo{pages}{2568--2575}.
\newblock
\href{https://doi.org/10.1016/j.ifacol.2020.12.302}{doi:\nolinkurl{10.1016/j.ifacol.2020.12.302}}


\bibitem[Zareer and Selmic(2025)]%
        {Zareer+25}
\bibfield{author}{\bibinfo{person}{Mohamed~N. Zareer} {and}
  \bibinfo{person}{Rastko~R. Selmic}.} \bibinfo{year}{2025}\natexlab{}.
\newblock \showarticletitle{Maximizing opinion polarization using Double Deep
  Q-Learning in social networks}.
\newblock \bibinfo{journal}{\emph{IEEE Access}}  \bibinfo{volume}{13}
  (\bibinfo{year}{2025}), \bibinfo{pages}{57398--57412}.
\newblock
\href{https://doi.org/10.1109/ACCESS.2025.3537397}{doi:\nolinkurl{10.1109/ACCESS.2025.3537397}}


\bibitem[Zhou et~al\mbox{.}(2024)]%
        {Zhou+24_2}
\bibfield{author}{\bibinfo{person}{Tianyi Zhou}, \bibinfo{person}{Stefan
  Neumann}, \bibinfo{person}{Kiran Garimella}, {and} \bibinfo{person}{Aristides
  Gionis}.} \bibinfo{year}{2024}\natexlab{}.
\newblock \showarticletitle{Modeling the impact of timeline algorithms on
  opinion dynamics using low-rank updates}. In \bibinfo{booktitle}{\emph{The
  ACM Web Conference~'24}}. \bibinfo{pages}{2694–2702}.
\newblock
\href{https://doi.org/10.1145/3589334.3645714}{doi:\nolinkurl{10.1145/3589334.3645714}}


\bibitem[Zhu et~al\mbox{.}(2021)]%
        {Zhu+21}
\bibfield{author}{\bibinfo{person}{Liwang Zhu}, \bibinfo{person}{Qi Bao}, {and}
  \bibinfo{person}{Zhongzhi Zhang}.} \bibinfo{year}{2021}\natexlab{}.
\newblock \showarticletitle{Minimizing polarization and disagreement in social
  networks via link recommendation}. In
  \bibinfo{booktitle}{\emph{NeurIPS~'21}}. \bibinfo{pages}{2072--2084}.
\newblock


\bibitem[Zhu and Zhang(2022)]%
        {Zhu+22}
\bibfield{author}{\bibinfo{person}{Liwang Zhu} {and} \bibinfo{person}{Zhongzhi
  Zhang}.} \bibinfo{year}{2022}\natexlab{}.
\newblock \showarticletitle{A nearly-linear time algorithm for minimizing risk
  of conflict in social networks}. In \bibinfo{booktitle}{\emph{KDD~'22}}.
  \bibinfo{pages}{2648–2656}.
\newblock
\href{https://doi.org/10.1145/3534678.3539469}{doi:\nolinkurl{10.1145/3534678.3539469}}


\end{thebibliography}
\appendix
\section{Proofs for Section~\ref{sec:model}}

\begin{proof}[Proof of Theorem~\ref{thm:equilibrium}]
For $\bm{z}\in [-1,1]^V$, we define
$\bm{g}_{\bm{\alpha}}(\bm z)=(I-\Lambda)\bm s+\Lambda P\bm{f}_{\bm{\alpha}}(\bm z)$.
Then, $\bm{z}^{(t)}=\bm{g}_{\bm{\alpha}}(\bm{z}^{(t-1)})$.
Since $\bm{s}\in [-1,1]^V$, $\bm{f}_{\bm{\alpha}}$ maps $[-1,1]^V$ to itself, $P$ is row-stochastic, and $\lambda_i\in[0,1)$ for every $i\in V$,
the map $\bm g_{\bm{\alpha}}$ maps the compact convex set $[-1,1]^V$ into itself.
Moreover, $\bm g_{\bm{\alpha}}$ is continuous because it is a composition of continuous maps. 
Therefore, by Brouwer's fixed-point theorem (see, e.g., \citet{Border85}),
there exists at least one equilibrium $\bm z^*\in[-1,1]^V$ satisfying
$\bm z^*
= \bm{g}_{\bm{\alpha}}(\bm{z}^*)
= (I-\Lambda)\bm{s}+\Lambda P\bm f_{\bm{\alpha}}(\bm z^*)$.
\end{proof}

\begin{proof}[Proof of Theorem~\ref{thm:uniqueness}]
Let $B_{\bm{\alpha}}=\Lambda P\Gamma$. 
For any vector $\bm{x}$, let $|\bm x|$ 
denote the vector obtained by taking componentwise absolute values, 
and let all vector inequalities be understood componentwise.
Since $f_{\alpha_i}$ is $\alpha_i$-Lipschitz for every $i\in V$, 
we have $|\bm f_{\bm{\alpha}}(\bm y)-\bm f_{\bm{\alpha}}(\bm z)| \le \Gamma|\bm y-\bm z|$ for any $\bm{y},\bm{z}\in[-1,1]$. 
Hence,
\begin{align*}
|\bm{g}_{\bm{\alpha}}(\bm{y})-\bm{g}_{\bm{\alpha}}(\bm{z})|
&= |\Lambda P(\bm{f}_{\bm{\alpha}}(\bm{y})-\bm f_{\bm{\alpha}}(\bm{z}))| \\
&\le \Lambda P|\bm{f}_{\bm{\alpha}}(\bm{y})-\bm{f}_{\bm{\alpha}}(\bm{z})|
\le B_{\bm{\alpha}}|\bm{y}-\bm{z}|.
\end{align*}
Let $\bm{y}^*$ and $\bm{z}^*$ be two equilibria. Then
\begin{align*}
|\bm{y}^*-\bm{z}^*|
= |\bm{g}_{\bm{\alpha}}(\bm{y}^*)-\bm{g}_{\bm{\alpha}}(\bm{z}^*)| 
\le B_{\bm{\alpha}}|\bm{y}^*-\bm{z}^*|.
\end{align*}
Applying this inequality repeatedly gives
$|\bm{y}^*-\bm{z}^*|
\le B_{\bm{\alpha}}^t|\bm{y}^*-\bm{z}^*|$
for all $t\ge 1$. Since $\rho(B_{\bm{\alpha}})<1$, we have $B_{\bm{\alpha}}^t\to 0$ as $t\to \infty$.
Thus, we have $\bm{y}^*=\bm{z}^*$, proving uniqueness.

Let $\bm z^*$ be the unique equilibrium. For any trajectory $(\bm z^{(t)})_{t\ge0}$,
\begin{equation*}
|\bm{z}^{(t)}-\bm{z}^*|
= |\bm{g}_{\bm{\alpha}}(\bm{z}^{(t-1)})-\bm{g}_{\bm{\alpha}}(\bm{z}^*)|
\le B_{\bm{\alpha}}|\bm{z}^{(t-1)}-\bm{z}^*|.
\end{equation*}
By induction, we have 
$|\bm{z}^{(t)}-\bm{z}^*|
\le B_{\bm{\alpha}}^t|\bm{z}^{(0)}-\bm{z}^*|$.
Since $B_{\bm{\alpha}}^t\to 0$, it follows that $\bm{z}^{(t)}\to\bm{z}^*$.

Finally, since $\rho(\Lambda P\Gamma) \le \|\Lambda P\Gamma\|_\infty = 
\max_{i\in V}\left(\lambda_i\sum_{j\in V}P_{ij}\alpha_j\right)$, 
we see that $\max_{i\in V}\left(\lambda_i\sum_{j\in V}P_{ij}\alpha_j\right)<1$ ensures $\rho(\Lambda P\Gamma)<1$.
\end{proof}

\section{Proofs for Section~\ref{sec:problem}}

\begin{proof}[Proof of Theorem~\ref{thm:nonmonotone}]
The example in Section~\ref{subsec:problem-characteristics} shows that deactivating mediation at additional nodes can increase the objective.
It remains to show that the objective function is not supermodular. 
Consider a three-node bidirectional clique on $V=\{1,2,3\}$ with unit edge weights, 
$\bm{s}=(-3/4,0,3/4)^\top$, $\bm{\lambda}=(2/5,2/5,2/5)^\top$, and $\bm{\alpha}=(2,2,2)^\top$. 
Here, $\rho(\Lambda P\Gamma)=\rho\left(\frac{4}{5}P\right)=4/5<1$, 
guaranteeing that the equilibrium $\bm{z}^*(T)$ of the AI-mediated FJ model with the mediation $\bm{f}_{\bm{\alpha}(T)}$ 
for any $T$ is unique.

By simple calculation, we have
\begin{equation*}
\bm{z}^*(\{2\})=\bm{z}^*(\emptyset)=(-9/28,0,9/28)^\top, 
\end{equation*}
\begin{equation*}
\bm{z}^*(\{1\})=(-9/44,45/308,36/77)^\top \ \text{with}\ \ \mathrm{PD}(\bm{z}^*(\{1\}))=\frac{22761}{23716}, 
\end{equation*}
and 
\begin{align*}
\bm{z}^*(\{1,2\})=(-33/128,15/128,27/64)^\top \\ \qquad \text{with}\ \ \mathrm{PD}(\bm{z}^*(\{1,2\}))=\frac{1953}{2048},
\end{align*}
resulting in 
\begin{align*}
&\left(\mathrm{PD}(\bm{z}^*(\{1,2\}))-\mathrm{PD}(\bm{z}^*(\{1\}))\right)
- \left(\mathrm{PD}(\bm{z}^*(\{2\}))-\mathrm{PD}(\bm{z}^*(\emptyset))\right) \\
&=-\frac{74295}{12142592}<0, 
\end{align*}
meaning that the objective function is not supermodular. 
\end{proof}

\begin{proof}[Proof of Theorem~\ref{thm:inapprox}]
We prove the result by constructing a polynomial-time reduction from Exact Cover by 3-Sets (X3C), which is known to be strongly NP-hard~\cite{Garey+02}.
An instance of X3C consists of a universe $U=\{e_1,\dots,e_n\}$ with $n=3b$ for some $b\in \mathbb{Z}_{>0}$ 
and a family of three-element subsets $\mathcal{F}=\{S_1,\dots,S_m\}$, where $S_j\subseteq U$ and $|S_j|=3$ for every $j\in \{1,\dots,m\}$. 
The question is whether there exists $\mathcal{S}\subseteq \mathcal{F}$ with $|\mathcal{S}|=b$ 
such that every element $e\in U$ is contained in exactly one subset in $\mathcal{S}$.
For each $e\in U$, let $d_e=|\{j\in \{1,\dots,m\}: e\in S_j\}|$. 
We assume without loss of generality that $d_e\geq 1$, since otherwise the X3C instance is trivially a no-instance.
We also have $\sum_{e\in U}d_e=3m$. 

We first introduce some key parameters: 
Fix a constant $\delta\in(0,1)$. 
Choose a positive integer $k_\delta$, depending only on $\delta$, such that $\delta(k_\delta +1)\ge 4$.
Choose also a positive integer $A_\delta$, depending only on $\delta$, 
such that $\frac{7A_\delta}{96} > (5A_\delta)^{1-\delta}$.
Set
\begin{equation*}
R=A_\delta m^{k_\delta},\quad \epsilon=\frac{1}{96Rm^3},\quad \text{and}\quad  c=\frac{1}{4}. 
\end{equation*}

We construct an instance of Problem~\ref{prob:deactivation} as follows: 
The node set is
\begin{equation*}
V = \{r_{e,\ell}: e\in U,\ \ell=1,\dots,R\}
\cup \{v_1,\dots,v_m\}
\cup \{d\}, 
\end{equation*}
where $r_{e,\ell}$ is the $\ell$-th node for element $e\in U$, 
nodes $v_1,\dots,v_m$ are nodes corresponding to $S_1,\dots,S_m\in \mathcal{F}$, and $d$ is an auxiliary node.
The edge set $E$ and their weights $W=(w_{ij})_{i,j\in V}$ are defined as follows: 
For every $e\in U$, $\ell\in \{1,\dots,R\}$, and $j\in \{1,\dots,m\}$ such that $e\in S_j$,
add the edge $(r_{e,\ell},v_j)$ with weight $w_{r_{e,\ell},v_j}=\epsilon$.
For every $j\in \{1,\dots,m\}$, add the edge $(v_j,d)$ with weight $w_{v_j,d}=1$.
Finally, add the edge $(d,v_1)$ with weight $w_{d,v_1}=1$.
Therefore, for every node $r_{e,\ell}$, the row-stochastic influence matrix $P$ satisfies
$P_{r_{e,\ell},v_j} = 1/d_e$ for every $j\in \{1,\dots,m\}$ such that $e\in S_j$.
We set the innate opinions as
\begin{align*}
&s_{r_{e,\ell}}=c\left(\frac{1}{d_e}-2\right)
\ \ (e\in U,\ \ell\in \{1,\dots,R\}),\\
\quad 
&s_{v_j}=c
\ \ 
(j\in \{1,\dots,m\}), 
\quad \text{and}\quad 
s_d=c. 
\end{align*}
Since $d_e\ge 1$ and $c=1/4$, all innate opinions lie in $[-1,1]$.
We set the susceptibility parameters as
\begin{align*}
&\lambda_{r_{e,\ell}}=\frac{1}{2}
\ \ 
(e\in U,\ \ell\in \{1,\dots,R\}),\\
&\lambda_{v_j}=0
\ \ 
(j\in \{1,\dots,m\}),
\quad \text{and}\quad 
\lambda_d=0.
\end{align*}
We set the extremizing parameters as
\begin{align*}
&\alpha_{r_{e,\ell}}=1
\ \ 
(e\in U,\ \ell\in \{1,\dots,R\}),\\
&\alpha_{v_j}=2
\ \ 
(j\in \{1,\dots,m\}),
\quad \text{and}\quad 
\alpha_d=1.
\end{align*}
Finally, set the budget to be $b=n/3$.
The stability condition $\rho(\Lambda P\Gamma)<1$ is satisfied. 
Indeed, by a simple calculation, we have $(\Lambda P\Gamma)^2=O$, meaning that the matrix $\Lambda P\Gamma$ is a nilpotent matrix. 
This can also be observed by the fact that the only nodes with positive susceptibility are the nodes $r_{e,\ell}$, 
each of which points only to nodes corresponding to subsets with zero susceptibility. 
Hence $\rho(\Lambda P\Gamma)=0<1$. 

Now consider any target set $T\subseteq V$. For $e\in U$, let
\begin{equation*}
k_e(T)
=
|\{j\in \{1,\dots,m\}: v_j\in T,\, e\in S_j\}|
\end{equation*}
be the number of selected nodes corresponding to the subsets that contain $e$.
Since all subset nodes $v_j$ and the auxiliary node $d$ have susceptibility zero, we have by definition that 
\begin{equation*}
z^*(T)_{v_j}=c
\ \ 
(j=1,\dots,m)
\quad \text{and}\quad 
z^*(T)_d=c.
\end{equation*}
Moreover, since $2c=1/2<1$, we have 
\begin{equation*}
f_{\alpha(T)_{v_j}}(c)
=
\begin{cases}
c, & v_j\in T,\\
2c, & v_j\notin T, 
\end{cases}
\end{equation*}
or equivalently, 
$f_{\alpha(T)_{v_j}}(c)
= c(2-\bm{1}[v_j\in T])$. 
For each element node $r_{e,\ell}$, its equilibrium opinion is 
\begin{align}\label{eq:equilibrium_representation}
z^*(T)_{r_{e,\ell}}
& = (1-\lambda_{r_{e,\ell}})s_{r_{e,\ell}}
+ \lambda_{r_{e,\ell}}\sum_{j:e\in S_j}P_{r_{e,\ell},v_j}f_{\alpha(T)_{v_j}}(z^*(T)_{v_j}) \nonumber \\
& = \frac{1}{2}s_{r_{e,\ell}}
+ \frac{1}{2}\sum_{j:e\in S_j}P_{r_{e,\ell},v_j}f_{\alpha(T)_{v_j}}(c) \nonumber \\
& =\frac{c}{2}\left(\frac{1}{d_e}-2\right)
+ \frac{1}{2}\sum_{j:e\in S_j}\frac{1}{d_e}c(2-\bm{1}[v_j\in T]) \nonumber \\
& =\frac{c}{2}\left(\frac{1}{d_e}-2\right)
+ \frac{c}{2}\left(2-\frac{k_e(T)}{d_e}\right) = \frac{c}{2d_e}(1-k_e(T)).
\end{align}
Thus, we see that 
\begin{equation}\label{eq:opinion_num_equivalence}
z^*(T)_{r_{e,\ell}}=0\quad \text{if and only if}\quad k_e(T)=1.
\end{equation}

From now on, we analyze the objective value. 
Let $\mathrm{OPT}$ be the optimal value of the constructed instance of Problem~\ref{prob:deactivation}. 
Suppose that the X3C instance is a yes-instance. 
Let $T$ be the set of subset nodes corresponding to an exact cover. 
Then $|T|=b$ and $k_e(T)=1$ for every $e\in U$. 
Hence, by \eqref{eq:opinion_num_equivalence}, for every $e\in U$ and $\ell\in \{1,\dots,R\}$, 
$z^*(T)_{r_{e,\ell}}=0$, 
meaning that the element nodes contribute zero to the polarization term. 
The subset nodes and the auxiliary node contribute $(m+1)c^2$ to the polarization term. 
On the other hand, for every (unordered) pair of an element node $r_{e,\ell}$ and a subset node $v_j$ such that $e\in S_j$, 
we know that $\overline{w}_{r_{e,\ell},v_j}=w_{r_{e,\ell},v_j}=\epsilon$ and the opinion difference is $c$; 
hence, the contribution of those pairs to the disagreement term is
\begin{equation*}
\epsilon c^2 R \sum_{e\in U}d_e
=3mR\epsilon c^2
=\frac{c^2}{32m^2}. 
\end{equation*}
The disagreement terms between subset nodes and the auxiliary node are zero, since all of these nodes have opinion $c$.
Therefore, we have 
\begin{equation*}
\mathrm{OPT} \leq (m+1)c^2+\frac{c^2}{32m^2}\eqqcolon \mathrm{UB}_\mathrm{yes}. 
\end{equation*}

Conversely, suppose that the X3C instance is a no-instance.
Consider any feasible target set $T$ with $|T|\le b$.
If $k_e(T)=1$ for every $e\in U$, then the subsets corresponding to the selected subset nodes form an exact cover.
Indeed, if $k_e(T)=1$ for every $e\in U$, then every element is covered exactly once by the selected subset nodes. 
Since each selected subset contains exactly three elements and $|U|=3b$, the number of selected subset nodes must be exactly $b$. 
As $|T|\le b$, no other type of node can be selected.
This contradicts the assumption that the X3C instance is a no-instance.
Therefore, there exists at least one element $e\in U$ such that $k_e(T)\neq 1$.
Since $k_e(T)$ is an integer, we have $|1-k_e(T)|\ge 1$. 
By \eqref{eq:equilibrium_representation} together with $d_e\le m$, we have that for every $\ell\in \{1,\dots,R\}$,
\begin{equation*}
|z^*(T)_{r_{e,\ell}}|
= \frac{c}{2d_e}|1-k_e(T)|
\ge \frac{c}{2m}, 
\end{equation*}
meaning that the element nodes $r_{e,\ell}$ corresponding to this $e$ contributes at least $R\frac{c^2}{4m^2}$ to the polarization term. 
The subset nodes and the auxiliary node again contribute $(m+1)c^2$ to the polarization term. 
On the other hand, for every element node $r_{e,\ell}$, we have
\begin{equation*}
|z^*(T)_{r_{e,\ell}}|\le \frac{c}{2}.
\end{equation*}
Therefore, the contribution of all pairs $\{r_{e,\ell},v_j\}$ such that $e\in S_j$ to the disagreement term is at least 
\begin{equation*}
\epsilon \left(\frac{c}{2}\right)^2 R \sum_{e\in U}d_e=\frac{c^2}{128m^2}. 
\end{equation*}
The disagreement terms between subset nodes and the auxiliary node are again zero. 
Hence, we have 
\begin{equation*}
\mathrm{OPT}
\ge
R\frac{c^2}{4m^2} + (m+1)c^2+\frac{c^2}{128m^2}\eqqcolon \mathrm{LB}_\mathrm{no}
\end{equation*}

Then we have 
\begin{equation*}
\mathrm{LB}_\mathrm{no} - \mathrm{UB}_\mathrm{yes} 
=R\frac{c^2}{4m^2} +\frac{c^2}{128m^2} - \frac{c^2}{32m^2}
\geq R\frac{c^2}{4m^2} - \frac{c^2}{32m^2}, 
\end{equation*}
which leads to 
\begin{align}\label{ineq:ratio_lb_no_ub_yes}
\frac{\mathrm{LB}_\mathrm{no}}{\mathrm{UB}_\mathrm{yes}}
&\geq 1 + \frac{R\frac{c^2}{4m^2} - \frac{c^2}{32m^2}}{\mathrm{UB}_\mathrm{yes}} \nonumber \\
&\geq 1 + \frac{8R-1}{96m^3}
\geq 1 + \frac{7R}{96m^3} 
= 1 + \frac{7A_\delta}{96}m^{k_{\delta}-3}, 
\end{align}
where the second inequality follows from $\mathrm{UB}_\mathrm{yes}\leq 3mc^2$. 

We know that $|E|=3mR+m+1\leq 5mR$. 
Since $R=A_\delta m^{k_\delta}$, 
\begin{equation*}
|E|^{1-\delta}
\le (5mR)^{1-\delta}
= (5A_\delta m^{k_\delta+1})^{1-\delta}
= (5A_\delta)^{1-\delta}m^{(k_\delta+1)(1-\delta)}.
\end{equation*}
Recall that by the choice of $k_\delta$, we have $\delta(k_\delta+1)\geq 4$, which is equivalent to 
$k_\delta -3 \geq (k_\delta+1)(1-\delta)$.
Recall also that by the choice of $A_\delta$, we have
\begin{equation*}
\frac{7A_\delta}{96} > (5A_\delta)^{1-\delta}.
\end{equation*}
Thus, by~\eqref{ineq:ratio_lb_no_ub_yes}, 
\begin{equation*}
\frac{\mathrm{LB}_\mathrm{no}}{\mathrm{UB}_\mathrm{yes}}
> 1 + (5A_\delta)^{1-\delta}m^{(k_\delta+1)(1-\delta)}
\geq 1 + |E|^{1-\delta}
> |E|^{1-\delta}. 
\end{equation*}

Suppose that there exists a polynomial-time $|E|^{1-\delta}$-approximation algorithm for Problem~\ref{prob:deactivation}. 
Run this algorithm on the constructed instance.
If the X3C instance is a yes-instance, then the algorithm returns a solution $T\subseteq V$ with objective value 
\begin{align*}
\mathrm{PD}(\bm{z}^*(T))\leq |E|^{1-\delta}\mathrm{OPT}\leq |E|^{1-\delta}\mathrm{UB}_\mathrm{yes}. 
\end{align*}
If the X3C instance is a no-instance, then every feasible solution $T$, including the algorithm's output, 
has objective value
\begin{align*}
\mathrm{PD}(\bm{z}^*(T))\geq \mathrm{LB}_\mathrm{no}>|E|^{1-\delta}\mathrm{UB}_\mathrm{yes}. 
\end{align*}
Therefore, such an approximation algorithm would decide X3C in polynomial time, 
which is impossible unless $\mathrm{P}=\mathrm{NP}$.
Noticing that the constants $k_\delta$ and $A_\delta$ are independent of the X3C instance, 
and all numerical input parameters have polynomially bounded numerators and denominators, we also obtain strong NP-hardness.
\end{proof}

\end{document}